\documentclass[11pt,letterpaper]{article}
\usepackage[margin=1.08in,top=1.02in,bottom=1.08in,headheight=14pt]{geometry}
\usepackage[T1]{fontenc}
\usepackage{lmodern}
\usepackage{amsmath,amssymb,amsthm,mathtools}
\usepackage{microtype}
\usepackage{booktabs,array}
\usepackage{xcolor}
\usepackage{tikz}
\definecolor{setblue}{HTML}{265780}
\definecolor{setgreen}{HTML}{086D62}
\definecolor{setrust}{HTML}{994327}
\definecolor{setink}{HTML}{263847}
\usepackage{algorithm,algpseudocode}
\definecolor{linkblue}{HTML}{1B477C}
\definecolor{citegreen}{HTML}{126252}
\usepackage[colorlinks=true,linkcolor=linkblue,citecolor=citegreen,urlcolor=linkblue,bookmarksnumbered=true]{hyperref}
\hypersetup{pdftitle={Tight Quantum Query Bounds for Maximum Matching},pdfauthor={Tianhang Lu, Runtian Ren, Shengcai Liu, Ke Tang},pdfsubject={Quantum algorithms and combinatorial optimization}}
\newtheorem{theorem}{Theorem}
\newtheorem{lemma}[theorem]{Lemma}
\theoremstyle{definition}
\newtheorem{definition}[theorem]{Definition}

\newcommand{\Oh}{\widetilde O}
\newcommand{\E}{\mathbb E}
\newcommand{\one}{\mathbf 1}
\newcommand{\eps}{\varepsilon}
\newcommand{\cP}{\mathcal P}
\newcommand{\cR}{\mathcal R}
\newcommand{\cB}{\mathcal B}
\newcommand{\cD}{\mathcal D}
\newcommand{\pos}[1]{(#1)_+}
\newcommand{\ip}[2]{\langle #1,#2\rangle}
\newcommand{\secname}[1]{Section~\ref{#1}}
\newcommand{\lem}[1]{Lemma~\ref{#1}}
\newcommand{\thm}[1]{Theorem~\ref{#1}}
\newcommand{\alg}[1]{Algorithm~\ref{#1}}
\newcommand{\run}{\mathsf{run}}

\algrenewcommand\algorithmicindent{1.35em}
\allowdisplaybreaks[1]

\title{Tight Quantum Query Bounds for Maximum Matching}
\author{Tianhang Lu$^{\ast}$\qquad Runtian Ren$^{\ast}$\qquad Shengcai Liu$^{\dagger}$\qquad Ke Tang$^{\dagger}$\\[0.65em]
{\small Guangdong Provincial Key Laboratory of Brain-Inspired Intelligent Computation}\\
{\small Department of Computer Science and Engineering}\\
{\small Southern University of Science and Technology, Shenzhen 518055, China}\\
{\small \texttt{liusc3@sustech.edu.cn}, \texttt{tangk3@sustech.edu.cn}}\\[0.3em]
{\footnotesize $^{\ast}$Equal contribution.\qquad $^{\dagger}$Corresponding authors.}}
\date{}
\makeatletter
\renewcommand{\@maketitle}{%
  \begin{center}
    \parbox{.64\linewidth}{\centering\LARGE\bfseries\@title\par}\par
    \vspace{.85em}
    {\large\begin{tabular}[t]{c}\@author\end{tabular}\par}
  \end{center}}
\makeatother
\begin{document}
\maketitle

\begin{abstract}
We give a bounded-error quantum algorithm that finds a maximum matching
in any simple undirected graph on $n$ vertices using
$\widetilde{O}(n^{3/2})$ queries to its adjacency matrix.
This improves the $O(n^{7/4})$ upper bound of Kimmel and Witter and
matches the $\Omega(n^{3/2})$ lower bound up to polylogarithmic factors.
The algorithm simulates a classical decision tree that assigns a weight
to each query before seeing its answer. The tree learns a subgraph and
certifies that its matching number equals that of the input graph.
A matching dual normally requires every edge to have price at
least one. We allow lower prices on unqueried pairs and control the
total shortfall on a maximum matching without knowing its edges.
In each batch, every pair that remains unqueried either has its
allowed shortfall halved or receives a price above one from a dual
solution. Summing the excess prices over a fixed maximum matching
bounds the remaining error. Short walks
on known edges and a common vertex partition let us encode odd-set
prices compactly enough to bound the weighted cost of the tree.
\end{abstract}

\section{Introduction}\label{sec:intro}

How many entries of a graph's adjacency matrix must a quantum algorithm
query to find a maximum matching? Two disjoint cliques of odd order
have no perfect matching, but adding any one edge between them creates
one. Even in a dense graph a single unseen edge can change the optimum.
At the other extreme, graphs of maximum degree one already require
$\Omega(n^{3/2})$ queries~\cite{TM}.

For general graphs, Kimmel and Witter~\cite{KW} obtained an $O(n^{7/4})$
query bound by simulating Gabow's algorithm~\cite{Gabow}. For bipartite
graphs, Blikstad et al.~\cite{Blikstad} achieved $O(n^{3/2}\log^2 n)$
queries using a cutting-plane method with one dual price per vertex.
A triangle shows why vertex prices alone do not suffice in general.
Assigning weight $1/2$ to each edge respects all degree constraints,
yet the total weight is $3/2$ and a matching has size at most one.
Edmonds' matching polytope~\cite{Edmonds} closes this gap by adding
a constraint for each odd set, introducing exponentially many potential
dual prices.

\subsection{Our Contributions}

We consider simple undirected graphs on $[n]$. A maximum matching is a
largest set of pairwise vertex-disjoint edges. Bounded error means success
probability at least $2/3$ on every input. The notation $\Oh$ and
$\widetilde\Theta$ suppresses polylogarithmic factors.

\begin{theorem}\label{thm:main}
In the adjacency-matrix model, the bounded-error quantum query complexity of finding a maximum matching in an $n$-vertex graph is $\widetilde\Theta(n^{3/2})$.
\end{theorem}

Thus general graphs and bipartite graphs have the same query exponent.
The upper bound uses $\Oh(n^{3/2})$ queries in the worst case and returns
the matching itself (\thm{thm:tree}).
The $\Omega(n^{3/2})$ lower bound holds even for computing the matching number~\cite{TM}.

Write $\nu(G)$ for the matching number of $G$.
We construct a classical decision tree that collects the edges it finds in a subgraph $H\subseteq G$ and returns a maximum matching of $H$.
A dual solution of cost close to $\nu(H)$ can certify that $\nu(G)$ is close to $\nu(H)$, provided it assigns enough price to the unseen edges.
Our algorithm controls the total pricing error on a maximum matching without knowing that matching.
It uses the edges already in $H$ to describe the prices needed in subsequent searches, even when the dual has many odd-set variables.
The bound counts queries alone.
The family of dual solutions over which the tree optimizes can be exponentially large.

\subsection{Our Techniques}

\paragraph{The cost of finding an edge.}
We call a classical query to a pair a \emph{probe} and call its answer positive if the pair is an edge.
A tree that always predicts a nonedge makes one mistake per positive probe.
The guessing-tree method of Lin and Lin~\cite{LL} and Beigi and Taghavi~\cite{BT} gives a quantum query bound of $O(\sqrt{TM})$ for a tree of depth $T$ with at most $M$ mistakes per path.
In the algorithm of Kimmel and Witter, the depth is $O(n^2)$ and each of $O(\sqrt n)$ phases can incur $O(n)$ mistakes.
These bounds give the exponent $7/4$.

We let the tree assign a weight $w$ to a pair before probing it.
A probe contributes $w$ to the first sum below and, if positive, $1/w$ to the second.
We prove that on every path of the tree
\[
 \sum_{\text{probes}} w=\Oh(n^2),\qquad \sum_{\text{positive probes}}1/w=\Oh(n).
\]
By \lem{lem:guess}, the quantum cost is bounded by a constant times the square root of the product.
With unit weights, the second bound allows only $\Oh(n)$ positive answers.
At weight $\sqrt n$, even $n^{3/2}$ probes that all return positive contribute just $n^2$ and $n$ to the two sums.
The challenge is to identify the pairs worth probing at higher weight using only earlier answers.

\paragraph{Certifying the matching number.}
A dual solution assigns nonnegative prices to vertices and odd sets.
The price of a pair is the sum of its endpoint prices and the prices of the odd sets containing both endpoints.
A \emph{cover} of $H$ gives each edge of $H$ price at least one.
Its cost counts each vertex price once and the price of each odd set $Q$ with multiplicity $(|Q|-1)/2$.
The minimum cost of a cover of $H$ is $\nu(H)$.
The cost of any cover bounds the total price of every matching, even one using edges outside $H$.

Fix a maximum matching $M$ of $G$ for the analysis.
Call the amount by which a price falls below one its \emph{shortfall}, and the amount by which it exceeds one its \emph{surplus}.
The total price of $M$ is $\nu(G)$ plus its surplus minus its shortfall.
Thus every cover of $H$ satisfies
\[
 \nu(G)-\nu(H)+\text{surplus on }M\le \text{cost of the cover}-\nu(H)+\text{shortfall on }M.
\]
Return to the opening example with two triangles in $H$ and a single edge joining them in $G$.
Give each triangle an odd-set price of one and set all other prices to zero.
The cover costs two, exactly $\nu(H)$, yet the joining edge has price zero.
Every perfect matching uses that edge, so the shortfall of one on that edge accounts for the entire gap $\nu(G)-\nu(H)$.
The inequality also gives us a way to reduce the gap even when some shortfalls persist, since a surplus on another edge of $M$ offsets them.

The tree works in batches, halving a target gap $nr$ in each batch.
Each search constructs a cover of cost at most $\nu(H)+nr/8$.
Each unqueried pair has a scale $a$, initially one, and an allowed shortfall proportional to $a/\log^3 n$.
We try to halve each scale once per batch.
If a pair remains unqueried and keeps its scale, one of the covers constructed in the batch gives it surplus at least $a/4$.
For an edge of $M$, the extra $a/2$ left by this failure to halve is at most twice that surplus.
Summing the inequality over the covers therefore bounds the sum of the new scales on the unqueried edges of $M$.
The same inequality applied to just one cover bounds the matching gap.
In the last batch the gap drops below one, so integrality gives $\nu(H)=\nu(G)$.

\paragraph{What a probe teaches us.}
Each search maintains a distribution on covers of the known graph.
If a pair has large expected shortfall, a \emph{coverage probe} tests whether it is an edge.
A positive answer rules out every cover underpricing it.
For a pair whose scale we hope to halve, we can also make a \emph{surplus probe}.
A positive answer adds a penalty for failing to supply the requested surplus.
In both cases we measure progress by the increase in the minimum of a convex program.
The total increase per search is $O(nr)$.
If each positive probe of weight $w$ accounts for an increase of order $r/w$ up to logarithmic factors, the sum of reciprocal weights is $\Oh(n)$.
We can afford a polylogarithmic number of searches at this cost.

A coverage probe at a fine scale may eliminate very little probability mass.
To see how a short description helps, suppose that a shortfall of order $a$ comes from prices that are too low by $g$ on a fraction $a/g$ of the distribution.
Ignoring logarithmic factors, we aim to describe the relevant prices of a nearly optimal cover to precision proportional to $g$ in $naw/g$ bits.
A regularizer whose cost grows with the description length can then be given coefficient $nr/(naw/g)=rg/(aw)$.
Moving a fraction $a/g$ of the mass out of the offending descriptions costs about $(rg/(aw))(a/g)=r/w$.
Section~\ref{sec:charge} makes this calculation precise when the shortfall is spread over several resolutions.

\paragraph{Predicting prices from known edges.}
The optimality conditions give a point in the matching polytope whose total weight is close to $\nu(H)$.
Where the search cannot secure a surplus, we use the part of this matching supported on edges found by surplus probes.
The small gap between the matching and a nearly optimal cover bounds the total excess price on those edges, weighted by the matching.
With only vertex prices, an edge of price one gives the rule $y\mapsto1-y$ for predicting one endpoint price from the other.
Along a path, the prediction depends only on the parity of its length.
We use short walks to give many starting vertices a common set of possible endpoints, so that a few stored prices can serve many predictions.

To keep walk endpoints dispersed, we filter surplus probes whenever we need a short description.
The filter maintains a potential for each rectangle of the adjacency matrix.
Each positive surplus probe increases the potential of every rectangle containing it.
Before a surplus probe we sum the potentials of the rectangles containing the pair.
If this sum is too large, the tree raises the weight of the pair and defers the probe.

To handle odd sets, we represent the large ones by a tree metric and predict positions in that tree along the same walks.
For the small ones we partition vertices into groups common to all covers that a search may later need to encode.
The description of each cover specifies exceptional lists of pairs for which the prediction may fail.
If a list occurs too often under the current distribution, the tree raises the weights of its pairs enough to use their full prices.
The bound on the number of lists is what makes these increases affordable.

\subsection{Related Work}

\paragraph{Quantum algorithms for matching.}
Ambainis and {\v S}palek~\cite{AS} and D\"orn~\cite{Dorn} studied quantum running times for matching in bipartite and general graphs.
In the adjacency-matrix model, Lin and Lin~\cite{LL} obtained an $O(n^{7/4})$ query bound for bipartite matching.
Kimmel and Witter~\cite{KW} achieved the same bound for general graphs.
For graphs of odd girth $g$, Senge~\cite{Senge} reports a bound of $\Oh(n^{3/2}\sqrt{1+n/g})$ by exploiting odd cycles in a half-integral solution.
For $g=\Theta(n)$ this gives $\Oh(n^{3/2})$, whereas for $g=3$ it gives only $\Oh(n^2)$.
Mirsohi, Irani, and Goodrich~\cite{MIG} study maximum-weight perfect matching in general graphs and bound running time with adjacency-list access.

\paragraph{Dual certificates.}
Blikstad et al.~\cite{Blikstad} obtain their bipartite bound by testing whether a specified set of pairs contains an edge.
They ask whether a similar query bound holds for general graphs, where the linear programming formulation makes their cutting-plane approach difficult to apply.
In the two-party communication model, Cheng et al.~\cite{CJSY} maintain a family of Tutte--Berge covers and obtain a deterministic $\Oh(n^{3/2})$-bit protocol for general graphs.
Our tree probes individual pairs. It can tolerate a cover that underprices some unseen edges, provided the total shortfall on a maximum matching is small.

\paragraph{Weighted decision trees.}
Beigi and Taghavi~\cite{BT} allow weights to depend on the node of a decision tree.
Cornelissen, Mande, and Patro~\cite{CMP} optimize edge weights for a given tree.
We use a binary specialization of this weighting approach (\lem{lem:guess}).
The matching algorithm chooses the weights as it learns the graph, increasing them where short descriptions of prices may fail.
The walks used to construct these descriptions are classical computations on known edges.
The limitations of Andrade J\'unior and Matsubayashi~\cite{walklim} concern quantum algorithms based on a classical walk independent of the input.

\paragraph{Lower bounds.}
Berzina et al.~\cite{BDFLS} and Zhang~\cite{Zhang} obtained $\Omega(n^{3/2})$ quantum query lower bounds for matching even on bipartite graphs.
Terao and Mori~\cite{TM} proved an $\Omega(n\sqrt{k})$ lower bound for deciding whether a matching of size $k$ exists.
We give their argument for $k=\lfloor n/4\rfloor$ in \secname{sec:pre}.

\paragraph{Organization.}
Section~\ref{sec:pre} gives the quantum simulation and the matching duality facts.
Section~\ref{sec:global} proves \thm{thm:main} assuming a local search guarantee.
Section~\ref{sec:search} constructs that search, using a description of covers whose existence we prove in Sections~\ref{sec:walk} and~\ref{sec:code}.
Section~\ref{sec:discussion} summarizes the path costs of the tree and discusses the remaining polylogarithmic gap.

\section{Preliminaries}\label{sec:pre}

We write $V=[n]$, identify a pair $xy$ with the unordered set $\{x,y\}$, and use $E_H(U)$ for the edges of a graph $H$ inside $U$.
When the graph is clear, we omit the subscript.
For a nonnegative weight $f$ on pairs, write $f(A)=\sum_{e\in A}f_e$, $|f|=\sum_e f_e$, and $d_f(x)=\sum_{y\ne x}f_{xy}$.
All logarithms have base two, and $u_+=\max\{u,0\}$.
Here dyadic means an integer power of two.

\subsection{Queries and the Adversary Bound}

The input is a string $X$ indexed by $\binom V2$, with $X_e=1$ if and only if $e\in E(G)$.
One query applies $|e,c\rangle\mapsto |e,c\oplus X_e\rangle$, extended linearly to superpositions.
A classical decision tree reads the bits individually.
The following version of the guessing-tree bound~\cite{LL,BT,CMP} lets it choose a probe weight using all earlier answers.

\begin{lemma}[Weighted decision-tree simulation]\label{lem:guess}
Let a deterministic binary decision tree compute a function with finite range.
Assign a positive weight $w$ to each probe before seeing its answer.
If on every path
\[
 \sum_{\text{all probes}}w\le T,\qquad \sum_{\text{positive probes}}1/w\le G,
\]
then the function has bounded-error quantum query complexity $O(\sqrt{TG})$.
\end{lemma}

\begin{proof}
It suffices to compute the leaf $L(X)$ reached by the input, since
the leaf determines the output. If $TG=0$ there is only one reachable
leaf. Otherwise set $\alpha=\sqrt{G/T}$. For each input $X$ and pair
$e$, form a vector $u_{X,e}$ with one coordinate per tree node.
At each visited node probing $e$ with weight $w$, put $\sqrt{\alpha w}$
for a zero answer and $1/\sqrt{\alpha w}$ for a one answer. All other
coordinates are zero.

Two paths to the same leaf agree at every probe. Paths to different
leaves contribute at exactly one node, their first divergence. The
weight there is fixed before the answer, so the coordinates multiply
to one. Hence
\[
 \sum_{e:X_e\ne Y_e}\ip{u_{X,e}}{u_{Y,e}}=\one_{L(X)\ne L(Y)},\qquad
 \sum_e\|u_{X,e}\|^2\le\alpha T+G/\alpha=2\sqrt{TG}.
\]
A common initial state and the target states $|L(X)\rangle$ have
Gram-matrix difference $\bigl(\one_{L(X)\ne L(Y)}\bigr)_{X,Y}$.
Thus the displayed vectors witness a filtered $\gamma_2$ norm
at most $2\sqrt{TG}$. If two distinct leaves are reachable, the
norm is at least one by Cauchy--Schwarz. Applying the state-conversion
bound of Lee et al.~\cite[Theorem~4.1, full version]{LMRSS}
with error $1/4$ gives the stated query bound. Measuring the leaf
register succeeds with probability at least $3/4$.
\end{proof}

\paragraph{The lower bound.}
We use the small-$k$ case of Terao and Mori~\cite[Theorem~6]{TM}.
Take $k=\lfloor n/4\rfloor$ and restrict the input to graphs consisting of exactly $k-1$ or $k$ disjoint edges.
Relate a graph on the first side to each graph obtained by adding one edge between its isolated vertices.
A graph with $k-1$ edges has $n-2k+2$ isolated vertices, while any of the $k$ edges on the other side can be removed.
The two degrees of the relation are $\binom{n-2k+2}{2}$ and $k$.
For a fixed input on either side, any bit distinguishes at most one related input.
The positive adversary bound of Ambainis~\cite{Ambainis} gives
\[
 \Omega\left(\sqrt{\binom{n-2k+2}{2}k}\right)=\Omega(n^{3/2}).
\]
The size of any maximum matching distinguishes the two cases.

\subsection{Matching Weights and Covers}\label{sec:dual}

For the rest of the paper $H$ denotes a graph of known edges on $V$.
We use two consequences of matching duality.
A cheap cover bounds the price of any matching, and a small gap between a cover and a matching weight tells us where the cover is nearly tight.

Extend all edge weights on $H$ by zero to the other pairs.
A \emph{matching weight} on $H$ is a nonnegative weight $f$ supported on $E(H)$ such that
\begin{equation}\label{eq:matching}
 d_f(x)\le 1\quad(x\in V),\qquad c_f(Q):=|Q|-2f(E(Q))\ge 1\quad(|Q|\text{ odd}).
\end{equation}
The second constraint says that at most $(|Q|-1)/2$ units of weight lie inside $Q$.
Every matching satisfies both constraints in \eqref{eq:matching}.
Conversely, Edmonds' matching polytope theorem~\cite{Edmonds} gives a distribution on matchings $M$ of $H$ with
\[
 f=\sum_M\Pr[M]\,\one_M,\qquad f_e=\Pr[e\in M],\qquad |f|=\E[|M|].
\]
Here $\one_M$ is the edge incidence vector.
The same distribution realizes all edge marginals, a fact we use in \lem{lem:delete}.

To interpret $c_f$ as a cut function, add a vertex $\bot$ and an edge of weight $1-d_f(x)$ between $x$ and $\bot$ for every $x\in V$.
Every original vertex now has weighted degree one.
Summing these degrees over $U\subseteq V$ and subtracting the internal edges twice gives the cut weight $c_f(U)=|U|-2f(E(U))$, even when $U$ has even size.
Write $w_f(I,J)$ for the weight between disjoint sets in this augmented graph.
Complements in cut identities include $\bot$.

A price vector $P=(p,\lambda)$ has nonnegative vertex prices $p_x$ and nonnegative prices $\lambda_Q$ for odd sets of size at least three.
Set $\lambda_{\{x\}}=0$ by convention.
The cost charges each constraint its price times its capacity.
Let $q_P$ denote the resulting price on a pair and $\ell_P$ its truncation at two.
\[
 C(P)=\sum_xp_x+\frac12\sum_Q(|Q|-1)\lambda_Q,\qquad q_P(xy)=p_x+p_y+\sum_{Q\supseteq\{x,y\}}\lambda_Q,\qquad \ell_P(e)=\min\{2,q_P(e)\}.
\]
We call $P$ a cover of $H$ if $q_P(e)\ge1$ for all $e\in E(H)$.
For any matching $M$ on $V$, each vertex price occurs at most once, and the price of $Q$ occurs once for each edge internal to $Q$.
Consequently
\[
 \sum_{e\in M}q_P(e)=\sum_{x\in V}p_x d_M(x)+\sum_Q\lambda_Q|M\cap\tbinom Q2|\le C(P).
\]
Here $d_M$ denotes degree in the matching.
The inequality holds even if some edges of $M$ are unknown.

For a matching weight $f$ on $H$, expand $\sum_e f_eq_P(e)$ in the same way.
Adding and subtracting this sum gives
\begin{equation}\label{eq:slack}
 C(P)-|f|=\sum_xp_x(1-d_f(x))+\frac12\sum_Q\lambda_Q(c_f(Q)-1)+\sum_{e\in E(H)}f_e(q_P(e)-1).
\end{equation}
All terms on the right are nonnegative when $P$ covers $H$.
A small gap therefore bounds both the total excess price on edges, weighted by $f$, and the total slack of odd sets, weighted by $\lambda$.

\paragraph{Rewarding selected edges.}
The search will need a nearly maximum matching weight that also assigns weight to selected edges.
We reward up to $u_e$ units of weight on each edge $e$ with one extra unit of objective per unit of weight.
For a fixed $f$, the part earning the bonus can be as large as $z_e=\min\{f_e,u_e\}$.
The dual penalty for this bonus explains the truncation at two.

We also need a finite family of covers that works for every choice of the bonus caps.
Let $\mathcal M(H)$ denote the matching weights on $H$.
Let $\cP$ consist of the price vectors whose positive odd sets are laminar, whose entries are multiples of $1/(2n^{12})$, and for which $p_x\le2$ and $\sum_{Q\ni x}\lambda_Q\le2$ for every $x$.
A family is laminar if any two of its sets are disjoint or one contains the other.
Write $\cP(H)$ for the members of $\cP$ covering $H$.

\begin{lemma}[Matching duality with capped bonuses]\label{lem:dual}
For every nonnegative weight $u$ on $E(H)$,
\begin{equation}\label{eq:bonus}
 \max_{\substack{f\in\mathcal M(H)\\
0\le z\le f,\ z\le u}}\bigl(|f|+|z|\bigr)=\min_{\substack{P\ge0\\
q_P|_{E(H)}\ge1}}\left(C(P)+\sum_{e\in E(H)}u_e\pos{2-q_P(e)}\right).
\end{equation}
Restricting the minimum to $\cP(H)$ increases its value by at most $n^{-9}$ for sufficiently large $n$.
Moreover $\log|\cP|=O(n\log n)$.
\end{lemma}

\begin{proof}
Write $f=x+z$ with $x,z\ge0$.
Conversely, $x,z\ge0$ with $x+z\in\mathcal M(H)$ and $z\le u$ give a feasible pair $(f,z)$ by setting $f=x+z$.
The objective becomes $|x|+2|z|$.
Dualizing the matching inequalities gives the prices $p,\lambda$ and the constraints $q_P(e)\ge1$ from the variables $x_e$.
For $z_e$ the corresponding constraint is $q_P(e)+\beta_e\ge2$, where $\beta_e\ge0$ is the multiplier of $z_e\le u_e$.
Taking $\beta_e=\pos{2-q_P(e)}$ minimizes $u_e\beta_e$.
Both linear programs are feasible and the primal is bounded, so strong duality gives \eqref{eq:bonus}.

Among the optimal prices choose one minimizing $\sum_Q |Q|(n+1-|Q|)\lambda_Q$.
Such a choice exists since the cost bounds all coordinates.
Suppose two sets $A,B$ of positive price cross, so $A\cap B$ and both differences are nonempty.
Decrease their prices by $\zeta=\min(\lambda_A,\lambda_B)$.
If the intersection is odd, increase the prices of $A\cap B$ and $A\cup B$ by $\zeta$.
If it is even, increase the prices of the two differences by $\zeta$ and each vertex price in $A\cap B$ by $\zeta$.
Singletons need no set price.
In each case the total cost is unchanged.
For an odd intersection, the union restores $\zeta$ to every pair contained in at least one of $A,B$, and the intersection restores the second $\zeta$ to pairs contained in both.
For an even intersection, the increased vertex prices restore $2\zeta$ to pairs inside the intersection and $\zeta$ to each pair joining it to a difference.
For a pair inside one difference the new set price restores $\zeta$.
Thus no pair price decreases and the bonus penalty cannot increase.
The secondary objective decreases by at least $2\zeta|A\setminus B||B\setminus A|$ in the first case and $2\zeta|A\cap B|(n+1-|A\cup B|)$ in the second, a contradiction.

We can add all singletons and $V$ to a laminar family.
Its inclusion tree then has $n$ leaves, and every internal node has at least two children, giving $O(n)$ sets.
Rounding positive prices up to the grid increases the cost by $O(n^2/n^{12})$ and cannot increase the penalty.
Cap each vertex price at two and traverse the inclusion forest from its roots, capping the cumulative set price at two on each chain.
The sets containing a given pair form the common part of two ancestor paths.
If the cap changes their contribution, the capped contribution alone is already two.
The same observation applies to a capped vertex price, so capping preserves $\ell_P$, feasibility, and the penalty.
Finally, the inclusion forest with the vertices attached at their lowest containing nodes, together with the grid prices, takes $O(n\log n)$ bits to describe.
\end{proof}

When $u=0$ the primal optimum is $\nu(H)$.
Thus the unrestricted minimum cover cost is $\nu(H)$, and the grid contains a price vector in $\cP(H)$ of cost at most $\nu(H)+n^{-9}$.

\section{From Local Covers to an Exact Matching}\label{sec:global}

We now give the basic decision tree and prove its correctness and query bound from a local search guarantee.
The tree stores all answers and writes $H$ for the graph of positive answers.
It probes only \emph{unknown} pairs, whose bits have yet to be read.
All choices, including the output matching, use fixed tie breaking.
The analysis compares $H$ with a maximum matching of $G$.
The algorithm needs access only to the transcript.

We organize the searches in batches.
Each batch should reduce the current upper bound on $\nu(G)-\nu(H)$ by a factor of two.
For sufficiently large $n$, set
\[
 b=\lceil\log n\rceil,\qquad m=\lfloor\log n\rfloor,\qquad d=(b+1)^{-3},\qquad \eps=10^{-6}.
\]
Batch $i$ has precision $r=r_i=2^{-i}$ and starts with
\begin{equation}\label{eq:invariant}
 \nu(G)-\nu(H)\le nr.
\end{equation}
The empty graph satisfies this for $i=1$.

Each unknown pair $e$ has two dyadic parameters, initially both one.
Its \emph{scale} $a_e$ controls how much a cover may underprice it.
Its \emph{weight} $w_e$ determines how much a probe of $e$ contributes to the two sums in \lem{lem:guess}.
Scales only decrease and weights only increase.
A pair \emph{survives} a batch if it is still unknown at the end.
We try to halve the scale of each surviving pair once per batch.
If we cannot do so, we obtain a cover giving the pair a surplus proportional to its current scale.
Section~\ref{sec:interface} states what one search must accomplish, including what it must remember when a scale is halved.
Section~\ref{sec:combine} uses the surpluses to bound the sum of the scales on a maximum matching.

\subsection{The Local Search}\label{sec:interface}

Each search has a \emph{domain} $\Omega$, a nonempty set of unknown pairs of scale $2\tau$ and weight $t$.
The search aims to advance them to scale $\tau$.
It can probe any unknown pair to enforce coverage, since its cover must have small total shortfall on a maximum matching.
It seeks a surplus only on $\Omega$.

At a smaller scale, a probe may be triggered by a smaller change in prices.
To detect such changes, later searches use short descriptions of covers.
The current search stores the data shared by all those descriptions in a \emph{record}.
The record is computed from known edges.
The cover to be described may be chosen much later, after more edges have become known.

Throughout Sections~\ref{sec:global}--\ref{sec:code}, we work with
the parameters of Algorithm~\ref{alg:global} for sufficiently large $n$.
In particular, $1/n\le r\le\tau\le1/2$ and $1\le t\le 2^b$,
and $r,\tau,t$ are dyadic. Every record uses the parameter values
of the search that produced it. Thus a source at $(r_s,a,v)$
has $r_s\ge r$ and $v\ge1$ when used in a later search.

\begin{definition}[Record for encoding covers]\label{def:record}
A record at $(r,\tau,t)$ with $r\le\tau\le1/2$ and $\tau t<1$ consists of a known graph $H_{\run}$, a marked set $A$, a partition of $A$ into groups of size $O(\tau/r)$, and the data for the following encoding procedure.
A \emph{list} consists of the pairs from one marked vertex to one group other than its own.
For every $P\in\cP(H_{\run})$ and dyadic $g\in[\tau,1/2]$, put
\begin{equation}\label{eq:eligible}
 D=1+\frac{C(P)-\nu(H_{\run})}{nr}.
\end{equation}
Given $P$ and $g$, the encoder produces a string of $O(b^2 Dn\tau t/g)$ bits.
Given the string and $g$, the decoder identifies $O(Dn\tau/g)$ lists and estimates $\ell_P(e)$ to within $\eps g$ for every pair of marks in different groups outside these lists.
The record, including the partition, is fixed from the transcript before $P$ is specified.
Both maps are deterministic and have access to the record.
\end{definition}

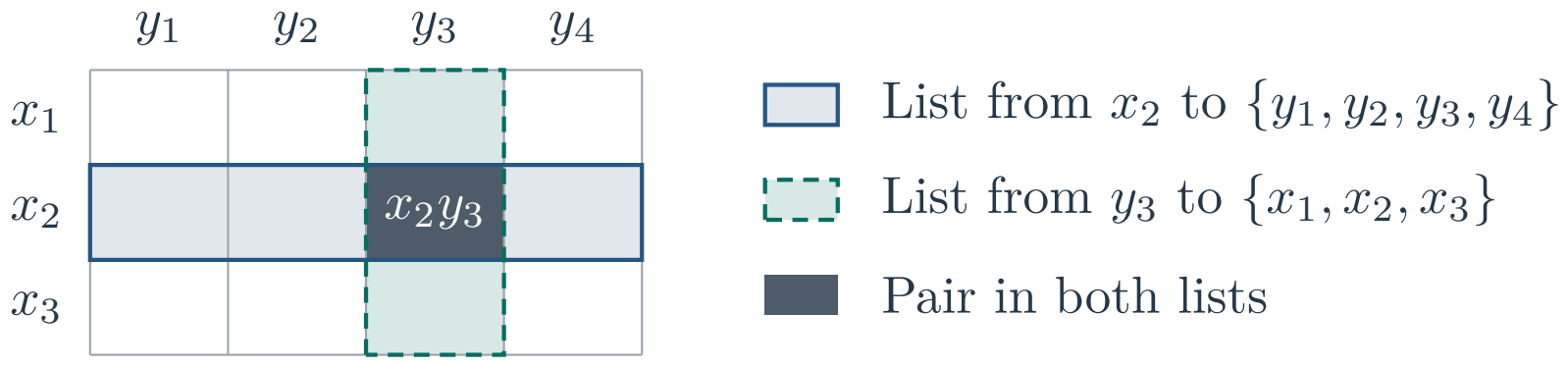
\begin{figure}[htb]
\centering
\begin{tikzpicture}[x=1cm,y=1cm,font=\small,text=setink]
\fill[setblue!14] (0,.64) rectangle (3.72,1.28);
\fill[setgreen!16] (1.86,0) rectangle (2.79,1.92);
\fill[setink!82] (1.86,.64) rectangle (2.79,1.28);
\foreach \i in {0,...,4}{\draw[setink!45,thin] (.93*\i,0)--(.93*\i,1.92);}
\foreach \i in {0,...,3}{\draw[setink!45,thin] (0,.64*\i)--(3.72,.64*\i);}
\draw[setblue,thick] (0,.64) rectangle (3.72,1.28);
\draw[setgreen,thick,densely dashed] (1.86,0) rectangle (2.79,1.92);
\foreach \i in {1,2,3}{\node at (-.36,{2.24-.64*\i}) {$x_{\i}$};}
\foreach \i in {1,2,3,4}{\node at ({.93*\i-.465},2.20) {$y_{\i}$};}
\node[text=white] at (2.325,.96) {$x_2y_3$};
\draw[fill=setblue!14,draw=setblue,thick] (4.55,1.55) rectangle (5.04,1.82);
\draw[fill=setgreen!16,draw=setgreen,thick,densely dashed] (4.55,.91) rectangle (5.04,1.18);
\fill[setink!82] (4.55,.27) rectangle (5.04,.54);
\node[anchor=west] at (5.2,1.685) {List from $x_2$ to $\{y_1,y_2,y_3,y_4\}$};
\node[anchor=west] at (5.2,1.045) {List from $y_3$ to $\{x_1,x_2,x_3\}$};
\node[anchor=west] at (5.2,.405) {Pair in both lists};
\end{tikzpicture}
\caption{The two possible lists containing the pair $x_2y_3$.}\label{fig:lists}
\end{figure}

The parameter $D$ is one plus the excess cost of $P$ in units of $nr$.
When $D$ is bounded and $\tau t$ is small compared with $g$, the string can be much shorter than the full representation of $P$.
There are two reasons a pair of marks may lack an estimate.
The record identifies all pairs whose endpoints are in the same
group. Their adjacency bits may still be unknown. When such a pair
advances to scale $\tau$, we raise its weight to $1/\tau$ so that
the full price vector suffices.
For pairs between groups, the lists can depend on $P$.
As Figure~\ref{fig:lists} illustrates, either endpoint can name a list containing the pair, so there are only two possible lists to check.
The bound on the number of lists specified by a string is independent of $t$.
This lets the search raise the weights of pairs on frequently specified lists at a cost independent of $t$ per list.

For each unknown pair $e$ we maintain the following \emph{source condition}.
If $a_e w_e<1$, the pair points to a record at $(r_s,a_e,v)$ with $v\le w_e$, in which its endpoints are marked and in different groups.
We call this its \emph{source}.
When $a_e w_e\ge1$, the search can use the full price vector and needs no record for $e$.
In particular, initialization requires no records.
Section~\ref{sec:charge} shows why the full description suffices as soon as $a_e w_e\ge1$.

\begin{lemma}[Local search guarantee]\label{lem:local}
Suppose \eqref{eq:invariant} holds and $r\le a_e\le1$, $1\le w_e\le2^b$ for every unknown pair.
Assume the source condition holds with at most $(b+1)^3$ records, each with $r_s\ge r$, $H_{\run}\subseteq H$, and $\nu(G)-\nu(H_{\run})\le nr_s$.
For a domain $\Omega$ as above with $\tau\ge r$, a deterministic search preserves the source condition and adds at most one record.
Let $H'$ denote the graph of positive answers at termination.
The search has the following guarantees.
\begin{enumerate}
\item It produces a cover $P$ of $H'$ with $C(P)\le\nu(H')+nr/8$.
Every still unknown pair $e$ has $q_P(e)\ge1-da_e/64$, using its scale at entry.
\item Each still unknown $e\in\Omega$ receives one of three updates.
A deferral raises $w_e$ and keeps $a_e=2\tau$.
An advance sets $a_e=\tau$.
The third update keeps $a_e=2\tau$ and certifies $q_P(e)\ge1+\tau/2$.
Only advances change scales.
Weights can increase on any unknown pair and stay dyadic and at most $2^b$.
\item With $w_e$ measured immediately before probing $e$, the search satisfies
\begin{equation}\label{eq:localcost}
 \sum_{\text{positive probes }e}\frac1{w_e}=O(nb^{10}),\qquad \sum_{\text{weight increases}}\Delta w_e=O(n^2 b^{10})+O(t|\Omega|/b^2).
\end{equation}
\end{enumerate}
A new record, if needed, uses $(r,\tau,t)$ and $H_{\run}=H'$.
\end{lemma}

The bound on weight increases includes all pairs, even those outside $\Omega$.
The term proportional to $t|\Omega|$ will be summed over repeated deferrals.
Its factor $1/b^2$ is what allows us to absorb it into the total weight bound below.
The constants in Definition~\ref{def:record} are uniform over calls.
\secname{sec:search} proves \lem{lem:local} using the encoding result of Sections~\ref{sec:walk} and~\ref{sec:code}.

\subsection{One Refinement per Batch}\label{sec:combine}

At the start of a batch, put every unknown pair on a pending list.
A pair leaves this list when it is probed, advances, or receives the promised surplus.
A deferral keeps it pending at a larger weight.
In particular, \emph{pending} determines eligibility for the current batch's domains, while \emph{unknown} determines eligibility for coverage probes.

\begin{algorithm}[htb]
\caption{The decision tree for maximum matching}\label{alg:global}
\begin{algorithmic}[1]
\State Start with $H$ empty and $a_e=w_e=1$ for every pair.
\For{$i=1,\ldots,m$}
    \State Set $r\gets2^{-i}$ and put all unknown pairs on the pending list.
    \For{$t=1,2,4,\ldots,2^b$}
        \For{$\tau=1/2,1/4,\ldots,r$}
            \State Let $\Omega$ consist of the pending pairs with $(a_e,w_e)=(2\tau,t)$.
            \If{$\Omega\ne\varnothing$}
                \State Run the search of \lem{lem:local} on $\Omega$, updating $H$, scales, weights, and sources.
                \State Remove probed pairs and nondeferred members of $\Omega$ from the pending list.
            \EndIf
        \EndFor
    \EndFor
\EndFor
\State \Return a maximum matching of $H$.
\end{algorithmic}
\end{algorithm}

In \alg{alg:global}, each scale has been halved at most $i-1$ times on entry to batch $i$, so a pending pair has scale at least $2r$.
A pair still pending after its domain is processed must have been deferred.
Its weight at least doubles, so the weight loop will reach it again unless it is probed first.
The same reasoning covers a pending pair whose weight is raised by a search on a different domain.
Weights are bounded by $2^b$, hence no pair is pending at the end.
Once advanced, a pair can still be probed for coverage in the same batch.
For example, a pair advanced from $1/2$ to $1/4$ at weight one can earn a surplus in the next batch and stay at $1/4$.
It may keep its source across any number of such batches while its weight stays below four.

There are at most $N=(b+1)^2$ searches per batch, so at most $(b+1)^3$ records in all.
A record made at precision $r_s$ has $r_s\ge r$ whenever it is used later, and its graph contains the graph at the start of its batch.
Thus \eqref{eq:invariant} at that time implies the gap condition for this record in every later call, including calls in the same batch.

\begin{proof}[Proof of \thm{thm:main} assuming \lem{lem:local}]
Fix a maximum matching $M$ of $G$ for the analysis.
Let $A_i$ denote the sum of the scales of the still unknown edges of $M$ after batch $i$, with $A_0=|M|$ and $r_0=1$.
We prove \eqref{eq:invariant} together with
\begin{equation}\label{eq:mass}
 A_i\le(i+1)Nnr_i.
\end{equation}
Both initial bounds follow from $|M|\le n/2$.

The factor $i+1$ allows an additive loss of order $Nnr_i$ per batch after accounting for the halving of $r_i$.
This explains the choice of $d$.
To make the accumulated shortfall $O(nr_i)$, we need $d\,iN=O(1)$ for $i\le b$.
Our choice gives $d\,iN\le1$.

Consider any search in batch $i$.
The total shortfall of its cover on $M$ is at most $dA_{i-1}/64$, since scales never increase and all known edges are covered.
Write $S_P=\sum_{e\in M}\pos{q_P(e)-1}$ for its total surplus on $M$.
Expanding the total price on $M$ and using \lem{lem:local} gives
\[
 \nu(G)+S_P-\sum_{e\in M}\pos{1-q_P(e)}=\sum_{e\in M}q_P(e)\le C(P)\le\nu(H')+nr_i/8.
\]
Rearranging, we obtain
\begin{equation}\label{eq:surplus}
 \nu(G)-\nu(H')+S_P\le nr_i/8+dA_{i-1}/64\le 5nr_i/32<nr_i/4,
\end{equation}
where we used \eqref{eq:mass} at $i-1$, $d\,iN\le1$, and $r_{i-1}=2r_i$.
Both terms on the left are nonnegative.
The first gives the required gap for the next batch, since $H$ can only grow.
If no search runs, there are no unknown pairs and $H=G$.

We use the second term to prove \eqref{eq:mass}.
A surviving edge that advances contributes half its old scale to $A_i$.
For each surviving edge that does not advance, its last search on a domain containing it gives surplus at least $a_e/4$.
The extra $a_e/2$ beyond the halved scale is therefore at most twice that surplus.
Charging each such edge once and using \eqref{eq:surplus} yields
\[
 A_i\le A_{i-1}/2+2\sum_{\text{searches in batch }i}S_P\le iNnr_i+Nnr_i/2.
\]
This proves \eqref{eq:mass} and closes the induction.
After batch $m$ the gap is less than one since $nr_m<2$.
Integrality proves correctness.

\medskip
\noindent\emph{Query cost.}
Let $W$ denote the sum of the initial weights and all weight increases along the path, including weights spent on pairs that are later read.
Equivalently, if $w_e^*$ is the largest weight ever assigned to $e$, then $W=\sum_e w_e^*$.
Within a single batch a pair enters a second domain only after a deferral, so its successive entry weights at least double.
Their sum is at most $2w_e^*$.
Counting domain membership first by pair, then by batch, gives
\[
 \sum_{\rm searches}t|\Omega|\le 2m\sum_e w_e^*\le 2bW.
\]
Summing \eqref{eq:localcost} over $O(b^3)$ calls now yields
\[
 W\le\binom n2+O(b^3\cdot n^2 b^{10})+O(W/b).
\]
For sufficiently large $b$ the last term is at most $W/2$, giving $W=O(n^2 b^{13})$.
Each pair is probed at most once, hence the total probe weight is at most $W$.
The other bound in \eqref{eq:localcost} gives $O(nb^{13})$ for the sum of reciprocal weights on positive probes.
Applying \lem{lem:guess} gives $\Oh(n^{3/2})$ queries for \alg{alg:global}, proving the upper bound in \thm{thm:main}.
The lower bound is proved in \secname{sec:pre}.
For the finitely many smaller values of $n$ we can read the input, returning the empty matching for $n\le1$.
\end{proof}

\section{Searching with Approximate Prices}\label{sec:search}

A local search must return a cheap cover and prepare the next search to work at a finer scale.
These requirements are linked.
If the search repeatedly finds edges on which a surplus is difficult to obtain, those same edges can reveal the prices of their endpoints.
We use a convex program to turn this observation into both a stopping criterion and a bound on the cost of the probes.

Fix a call at precision $r$ on a domain $\Omega$ of scale $2\tau$ and weight $t$.
Scales stay fixed until the last operation of the call.
Weights may increase earlier.
An unknown pair in $\Omega$ remains eligible for a surplus probe exactly while its weight is still $t$.
Every unknown pair remains eligible for a coverage probe.

Sections~\ref{sec:reg} and~\ref{sec:choose} give the program and the probe rules.
Section~\ref{sec:charge} bounds the number of positive answers in the weighted sense of \lem{lem:guess}.
Section~\ref{sec:extract} uses the final optimizer to produce the data needed for a new record.

\paragraph{What the search must collect.}
A record may exclude a few vertices, forcing us to double the weights of the pairs incident to them.
A single vertex can be incident to every pair of $\Omega$.
We therefore measure the loss of a vertex by its degree in the initial domain as well as by its contribution to the vertex count.
Fix the following parameters for the entire call.
\begin{equation}\label{eq:mu}
 s=1/r,\qquad S=s/t,\qquad \omega=\frac{r}{1024\tau},\qquad \mu_x=1+\frac{n\deg_\Omega(x)}{|\Omega|}.
\end{equation}
Here $\deg_\Omega(x)$ counts candidate pairs, regardless of their input bits.
Because each candidate has two endpoints, $\sum_x\mu_x=n+2n=3n$.
For any $X\subseteq V$,
\begin{equation}\label{eq:domain}
 |\{e\in\Omega:e\cap X\ne\varnothing\}|\le\frac{|\Omega|}{n}\sum_{x\in X}\mu_x.
\end{equation}
Thus discarding vertices of total $\mu$-weight $O(n/b^2)$ defers at most $O(|\Omega|/b^2)$ pairs.
This accounts for the domain-dependent term of \eqref{eq:localcost}.

Let $J$ consist of the edges found by positive surplus probes in this call.
We will use a walk on these edges to predict prices.
For $\tau t<1$, we want each endpoint of the walk to have probability $O(1/S)$, where $S=1/(rt)$.
To prevent many edges of $J$ from concentrating on a few rows and columns, we impose a bound on every rectangle of the adjacency matrix.
Write $e_J(I,B)$ for the number of ordered incidences $(x,y)\in I\times B$ with $xy\in E(J)$, counting both orientations when appropriate.
When $\tau t<1$, we require
\begin{equation}\label{eq:rect}
 e_J(I,B)\le 4\log(n+1)(|I|+|B|)+4(t^2/n)|I||B|\qquad(I,B\subseteq V).
\end{equation}
The next lemma gives sufficient conditions for turning $J$ into a record.
The matching weight $f$ will let us use the slack identity \eqref{eq:slack}.
The portion $z$ of $f$ supported on $J$ supplies the walk.
An ordinary mark must have enough incident weight for the walk to start there.
We can explicitly store the prices of $O(n\tau)$ extra marks, which need no walk.

\begin{lemma}[Encoding covers from known edges]\label{lem:encode}
Let $r,\tau,t$ be dyadic with $1/n\le r\le\tau\le1/2$,
$1\le t\le 2^b$, and $\tau t<1$. Use the parameters in
\eqref{eq:mu}. Suppose $J\subseteq H_{\run}$ satisfies
\eqref{eq:rect} and $f$ is a matching weight on $H_{\run}$
with a subweight $0\le z\le f$ supported on $J$ such that
\begin{equation}\label{eq:subweight}
 \nu(H_{\run})-|f|\le nr,\qquad z_e\le\frac{\omega}{b^8t}.
\end{equation}
Mark as ordinary all vertices $x$ for which $d_z(x)\ge\omega\mu_x$.
In addition, mark any set of at most $2048n\tau$ other vertices.
By removing ordinary marks of total $\mu$-weight $O(n/b^2)$, one can form a record as in Definition~\ref{def:record} with the remaining marks.
The construction uses only the given data.
\end{lemma}

Sections~\ref{sec:walk} and~\ref{sec:code} prove \lem{lem:encode}.
For now our task is to enforce \eqref{eq:rect} and obtain $f,z$ satisfying \eqref{eq:subweight} from the same search.

\subsection{A Single Optimization Problem}\label{sec:reg}

At any stage the algorithm chooses a distribution $\pi$ on the current grid covers $\cP(H)$ and a number $h_x\in[0,\tau]$ at each vertex.
The number $h_x$ is the surplus we ask vertex $x$ to contribute to a pair.
For each pair $e$ define the expected shortfall and surplus, using the truncated prices, by
\[
 B_e^-=\E_\pi[\pos{1-\ell_P(e)}],\qquad B_e^+=\E_\pi[\pos{\ell_P(e)-1}].
\]
Their difference $B_e^+-B_e^-$ equals $\E_\pi[\ell_P(e)]-1$.
We need the two expectations separately.
For instance, when $H$ is empty we can use the zero vector and a vector pricing just one endpoint of $e$ at two.
An equal mixture gives mean price one but expected shortfall $1/2$.
If the pair is an edge, the first cover must be eliminated.
On edges already in $H$, in particular on $J$, every candidate is a cover and the shortfall is zero.

We minimize the following objective over the probability simplex for $\pi$ and the box for $h$.
The term $\cB$ is a convex regularizer defined below.
\begin{equation}\label{eq:objective}
 \Psi(\pi,h)=\E_\pi[C(P)]+\cB(\pi)+\frac{\omega}{2\tau}\sum_x\mu_x(6\tau-h_x)^2+ \frac{\omega}{b^8t}\sum_{xy\in E(J)}\pos{h_x+h_y-B_{xy}^+}.
\end{equation}
The first term controls the cost of the cover we return.
The regularizer will measure how much the distribution must change when we find an edge.
The last two terms govern the choice of $h$.
The quadratic favors $h_x=\tau$, while each edge $xy$ of $J$ incurs a penalty for failing to supply surplus $h_x+h_y$.
If the optimum has $h_x<\tau$, reducing the penalty on incident edges must compensate for moving away from the preferred value.
In Section~\ref{sec:extract} this tradeoff will give a lower bound on the weight incident to $x$.

The coefficient of each edge penalty is the cap on $z_e$ in \eqref{eq:subweight}.
To choose $\omega$, observe that the quadratic term at $h=0$ is proportional to $n\omega\tau$.
It must fit within a budget of order $nr$, which suggests $\omega$ proportional to $r/\tau$.
At $h=0$ all edge penalties vanish and the quadratic term is
\[
 18\omega\tau\sum_x\mu_x=54n\omega\tau=54nr/1024.
\]
This leaves room for the regularizer within the allowance $nr/8$ in \lem{lem:local}.

\paragraph{Regularizing a string distribution.}
Every deterministic representation of a cover by a string induces a distribution on strings when $P$ is drawn from $\pi$.
We need a convex function that detects a change in the expectation of any bounded function of the string.
We also need its derivative in a coordinate to grow at most linearly with the length of that string.
The curvature $1/x$ of $x\ln x$ suggests the following piecewise quadratic choice.
We round the curvature on dyadic intervals and cap it near zero, using a smaller cutoff for longer strings.
For a binary string $z$ put $k_z=2|z|+10b$ and $\rho_z=2^{-k_z}$.
For a distribution $p$ on strings use $\cR(p)=\sum_z F_{k_z}(p_z)$, where $F_k(0)=F'_k(0)=0$ and the continuous derivative is specified by
\[
 F''_k(x)=\begin{cases}2^j&2^{-j-1}<x<2^{-j},\quad 0\le j<k,\\
2^k&0<x<2^{-k}.\end{cases}
\]
The bottom interval contributes one to the integral of $F_k''$, and each of the $k$ other intervals contributes $1/2$.
Thus $0\le F'_k\le 1+k/2$.
The total cutoff satisfies $\sum_z\rho_z\le2^{-10b}\sum_{j\ge0}2^j2^{-2j}\le2n^{-10}$.
For $0\le X_z\le1$ write $pX=\sum_z p_zX_z$.
For a change from $p$ to $p'$, the error in the first-order approximation to $\cR$ is its Bregman divergence.
We claim
\begin{equation}\label{eq:div}
 \cD(p',p):=\cR(p')-\cR(p)-\ip{\nabla\cR(p)}{p'-p} \ge\frac{(p'X-pX)^2}{4(pX+p'X+2n^{-10})}.
\end{equation}
Indeed, between $p_z$ and $p'_z$ the second derivative is at least $1/(2(p_z+p'_z+\rho_z))$ almost everywhere.
Integrating twice gives a lower bound $(p'_z-p_z)^2/(4(p_z+p'_z+\rho_z))$ on the contribution of coordinate $z$.
Writing $m_z=p_z+p'_z+\rho_z$, Cauchy--Schwarz now gives
\[
 (p'X-pX)^2\le\left(\sum_z\frac{(p'_z-p_z)^2}{m_z}\right)\left(\sum_z m_z X_z^2\right)\le4\cD(p',p)(pX+p'X+2n^{-10}),
\]
where $X_z^2\le X_z$.
We will use both directions of the resulting comparison
\begin{equation}\label{eq:transfer}
 p'X\le1.01\,pX+O(\cD(p',p)+n^{-10}),
\end{equation}
where we may exchange $pX$ and $p'X$ while retaining $\cD(p',p)$ in that order.
Indeed, \eqref{eq:div} bounds the absolute difference by $(pX+p'X+2n^{-10})/400+400\cD(p',p)$.
Moving the small multiple of the left-hand expectation to the left gives \eqref{eq:transfer}.

\paragraph{Using the records.}
All distributions used in a search come from the same $\pi$.
Fix the coordinate set of $\pi$ at entry to the search, and force the mass of $P$ to zero if $P$ ceases to cover $H$.
We identify each price vector with its full string from \lem{lem:dual}.
For each source $(r_s,a,v)$ in use at entry and each resolution $g=a,2a,\ldots,1/2$, let $j$ index this record and resolution.
Write $s_j(P)$ for the string supplied by Definition~\ref{def:record} and $\mathcal L_j(z)$ for the lists specified by a string $z$.
The string distribution and the probability of a particular list $L$ are
\[
 \pi_j(z)=\sum_{P:\,s_j(P)=z}\pi(P),\qquad p_{jL}=\sum_{z:\,L\in\mathcal L_j(z)}\pi_j(z).
\]
Both are linear in $\pi$.
In particular, for any function $X$ of the string, $\pi_jX=\E_\pi[X(s_j(P))]$.
The algorithm can measure this expectation without distinguishing covers with the same string.

At the start of the call, all lists at every resolution are inactive.
If a pair lies on a specified list, its price estimate at resolution $g$ may be unusable.
Section~\ref{sec:charge} will use this string only for a component of the price with range $g$, so a failure of probability $\gamma_j$ costs at most $g\gamma_j$ in expectation.
We allot $\eps da/b$ to each of at most $b$ resolutions per list, so set $\gamma_j=\eps da/(bg)$.
For a list of probability $p$ use the cost
\[
 A_{jL}(p)=\begin{cases}(p-\gamma_j)_+&\text{if inactive},\\
p&\text{if active}.\end{cases}
\]
We activate a list only when $p>\gamma_j$.
The strict inequality ensures that in a neighborhood of the current minimizer the two functions differ by the constant $\gamma_j$.
The minimizer remains locally optimal and, by convexity of the new objective, globally optimal.
We can charge an exact increase in the minimum at activation, regardless of later changes in the list probability.

For a source of scale $a$ and original weight $v$, the string length bound is proportional to $av/g$ with the other parameters fixed.
We weight its regularizer by the reciprocal factor $g/(av)$.
The list count bound contains only $a/g$, so we can give the list term the larger coefficient $bg/a$.
With $u=r/b^7$, the full regularizer is
\begin{equation}\label{eq:reg}
 \cB(\pi)=u\cR(\pi)+u\sum_j\left(\frac{g}{av}\cR(\pi_j)+\frac{bg}{a}\sum_L A_{jL}(p_{jL})\right).
\end{equation}
The factor $b$ in the list coefficient compensates for splitting the allowed error among at most $b$ resolutions.
The string maps and their coefficients stay fixed throughout the call.
During the loop, a pair with $a_e w_e<1$ keeps its source from
the start of the call. Once the pair is probed or $a_e w_e\ge1$,
we clear its source pointer. New sources are assigned only at
the final advancement step.

For any current candidate $P$ let $D_H=1+(C(P)-\nu(H))/(nr)$.
At each source the parameter $D$ in \eqref{eq:eligible} satisfies
\[
 D\le1+\frac{C(P)-\nu(H)+nr_s}{nr_s}\le 2D_H,
\]
since $P$ covers the source graph, $\nu(H)-\nu(H_{\run})\le nr_s$, and $r_s\ge r$.
Thus every coordinate $R_P$ of a subgradient of $\cB$ obtained by choosing slopes in $[0,1]$ at its hinges satisfies
\begin{equation}\label{eq:deriv}
 0\le R_P\le \frac{nr+C(P)-\nu(H)}{100}.
\end{equation}
To see this, increasing $\pi(P)$ changes just one string coordinate at each $j$, and changes $p_{jL}$ only for lists specified by $s_j(P)$.
Before multiplication by $u$, the full string contributes $O(nb)$ by the derivative bound for $F_k$.
For one index $j$ the other two contributions are bounded by
\[
 \frac{g}{av}\,O(b^2D_Hnav/g)=O(b^2D_Hn),\qquad \frac{bg}{a}\,O(D_Hna/g)=O(bD_Hn).
\]
Here $na/g\ge1$, so the additive $10b$ in $k_z$ is absorbed by the string bound.
There are $O(b^3)$ sources and at most $b$ resolutions per source.
The total before multiplication by $u$ is $O(b^6D_Hn)$.
This is why we took $u=r/b^7$, leaving a factor $O(1/b)$ in front of $D_Hnr$.
This proves \eqref{eq:deriv} for sufficiently large $n$.

\paragraph{The available increase.}
The minimum of \eqref{eq:objective} lies in $[\nu(H),\nu(H)+nr/8]$.
For the lower bound, every candidate costs at least $\nu(H)$ and the remaining terms are nonnegative.
For the upper bound take $h=0$ and a point mass on the cover of cost at most $\nu(H)+n^{-9}$ from \lem{lem:dual}.
For the point mass $\delta_P$, the supporting hyperplane inequality gives $0=\cB(0)\ge\cB(\delta_P)-R_P$.
For the chosen cover \eqref{eq:deriv} bounds this by $(nr+n^{-9})/100$.
Adding $54nr/1024$ for the quadratic term gives the claim.

Throughout the search the minimum is nondecreasing.
An activation raises it, a positive answer restricts the feasible set and may add a nonnegative penalty, and the other operations leave the program unchanged.
By \eqref{eq:invariant} the matching number can grow by at most $nr$.
Hence the sum of all increases in the minimum during this call is at most $nr+nr/8\le2nr$.

\subsection{Choosing Probes and Raising Weights}\label{sec:choose}

A surplus probe can add an edge to $J$.
Before making one, we must decide whether we can accommodate a positive answer while preserving \eqref{eq:rect}.
We first give the rule for this decision, then combine it with the two tests for choosing a probe.

\begin{lemma}[Filtering surplus probes]\label{lem:filter}
Suppose distinct unordered pairs are presented online.
There is a deterministic rule that decides whether to probe or defer each pair before seeing its bit.
If $h$ probes return one, the rule defers at most $2(h+1)n/t^2$ pairs, and the graph of positive probes satisfies \eqref{eq:rect}.
\end{lemma}

\begin{proof}
Write $\delta=t^2/n$.
For $\delta\ge1$ we may probe every pair, since $e_J(I,B)\le |I||B|$.
Otherwise consider every ordered rectangle $I\times B$ with $I,B$ nonempty subsets of $V$.
It contains an unordered pair if at least one orientation lies in the rectangle.
Count the pair only once, even if both orientations do.
With $h_{IB}$ positive probes and $u_{IB}$ deferrals in this rectangle, give it weight
\[
 W_{IB}=(n+1)^{-2(|I|+|B|)}2^{h_{IB}}(1+\delta)^{-u_{IB}}.
\]
Use the sum of these weights as a potential.
A positive answer doubles the weights of all rectangles containing the pair.
A deferral divides the same weights by $1+\delta$.
Initially the potential is at most $(n/(n^2+n+1))^2<1/n^2$, by summing the geometric series with $n^j$ as an upper bound on the number of sets of size $j$.

Defer a pair if the sum of the weights of the rectangles containing it exceeds $1/n^2$.
Each deferral removes a fraction $\delta/(1+\delta)$ of that sum, decreasing the potential by more than $\delta/(2n^2)$.
A positive probe increases it by at most $1/n^2$, and a negative probe leaves it unchanged.
Nonnegativity of the potential gives the bound on deferrals.
Since the pairs are distinct, the potential never exceeds $(h+1)/n^2\le1$.
Taking logarithms for one rectangle gives
\[
 h_{IB}\le2\log(n+1)(|I|+|B|)+u_{IB}\log(1+\delta).
\]
Use $u_{IB}\le|I||B|$ and $\log(1+\delta)\le2\delta$ and count at most two orientations for each positive probe.
This gives \eqref{eq:rect}, including the trivial case of an empty rectangle.
\end{proof}

\paragraph{The search loop.}
Start with $J$ empty and the lists inactive.
On each iteration minimize \eqref{eq:objective}, choose a minimizer by fixed tie breaking, and apply the following rules in order.
\begin{enumerate}
\item Activate every inactive list with $p_{jL}>\gamma_j$.
For each activated list at index $j$, set $w_e\gets\max\{w_e,1/a\}$ for each unknown pair on the list whose source is the record indexed by $j$.
These pairs can now use the full price until their scales change.
The same minimizer is still valid.
\item Select any violated test in the following table, using fixed tie breaking.
If there is none, stop.
\begin{center}
\begin{tabular}{@{}lll@{}}
\toprule
Probe & Eligible unknown pairs & Violation\\
\midrule
Coverage & All $e$ & $B_e^->da_e/64$\\
Surplus & $e=xy\in\Omega$ with $w_e=t$ & $h_x+h_y-B_e^+>\tau/4$\\
\bottomrule
\end{tabular}
\end{center}
\item For a surplus test with $\tau t<1$, present the pair to \lem{lem:filter}.
If the rule defers the pair, double its weight and begin the next iteration.
In every other case probe the selected pair at weight $w_e$ and cache its bit.
On a positive answer add the edge to $H$, restrict $\pi$ to covers of $H$, and also add the edge to $J$ if this was a surplus probe.
\end{enumerate}
Whenever a still unknown pair of $\Omega$ has its weight increased in this loop, it is deferred from this domain.
It remains eligible for coverage probes.
Thus the filter sees distinct pairs and each iteration that continues reads a new bit or removes a pair from surplus consideration.
The loop terminates.

\paragraph{The cover at termination.}
Return the coordinatewise mean $\overline P=\sum_{P\in\cP(H)}\pi(P)P$.
Every candidate covers $H$.
The cost and the untruncated pair prices are linear, so
\[
 C(\overline P)=\E_\pi[C(P)]\le\Psi(\pi,h)\le\nu(H)+nr/8,\qquad q_{\overline P}(e)=\E_\pi[q_P(e)]\ge 1\quad(e\in E(H)).
\]
The mean may have crossing odd sets.
Only the individual candidates need laminar support for encoding.

For an unknown pair, $q_{\overline P}(e)\ge\E_\pi[\ell_P(e)]=1+B_e^+-B_e^-$.
The coverage test has stopped, so $B_e^-\le da_e/64$.
For a nondeferred $xy\in\Omega$ still unknown we also have $B_{xy}^+\ge h_x+h_y-\tau/4$, hence
\begin{equation}\label{eq:stop}
 q_{\overline P}(xy)\ge1+h_x+h_y-\tau/4-2d\tau/64.
\end{equation}
If either endpoint has $h$-value $\tau$, the surplus is at least $\tau/2$.
We will advance the other pairs, except for a small set of final deferrals.

\subsection{One Estimate for Both Probes}\label{sec:charge}

We now show that a positive probe of weight $w$ raises the minimum by $\Omega(r/(b^{10}w))$.
The total increase of at most $2nr$ will then give the first bound in \eqref{eq:localcost}.

Fix a positive probe of $e$, write $a=a_e$ and $w=w_e$, and denote the old and new minimizers by $(\pi,h)$ and $(\pi',h')$.
Let $\Delta$ denote the increase of the minimum due to the probe, before any further activations.
The new point was feasible before the probe.
The old objective has nonnegative directional derivative towards it.
Subtracting that derivative from the change in the old objective gives a lower bound on the change.
The linear terms cancel, the hinges leave nonnegative remainders, and the smooth terms give their Bregman divergences.
Adding the penalty for the newly found edge, if any, gives
\begin{equation}\label{eq:progress}
 \Delta\ge u\cD(\pi',\pi)+u\sum_j\frac{g}{av}\cD(\pi'_j,\pi_j) +\frac{\omega}{2\tau}\sum_x\mu_x(h'_x-h_x)^2+\text{new penalty},
\end{equation}
where $a,v$ inside the sum belong to $j$.
Write $\widetilde B_e^\pm$ for the expectations at $\pi'$.
The new penalty is zero for coverage and $\omega(h'_x+h'_y-\widetilde B_e^+)_+/(b^8t)$ for surplus.

The useful direction of comparison is different for the two probes.
A positive coverage probe forces the expected shortfall to drop to zero, so we must bound how much it can fall.
A positive surplus probe adds a penalty that the new optimizer can avoid by increasing the expected surplus, so we must bound how much it can rise.
We claim
\begin{equation}\label{eq:both}
 \begin{aligned} B_e^-&\le1.02\,\widetilde B_e^-+da/1000+O(aw\Delta/u),\\
\widetilde B_e^+&\le1.02\,B_e^++da/1000+O(aw\Delta/u). \end{aligned}
\end{equation}
When $aw\ge1$, apply \eqref{eq:transfer} directly to the two functions of the full price.
The divergence term is at most $\Delta/u\le aw\Delta/u$ by \eqref{eq:progress}, and $n^{-10}=o(da)$ since $a\ge1/n$.

Suppose $aw<1$.
The full string alone would give an error term $O(\Delta/u)$, too large by a factor $1/(aw)$.
To use the shorter strings, let $Y^\pm=(\pm(\ell_P(e)-1))_+$, so $0\le Y^\pm\le1$ and $\E_\pi[Y^\pm]=B_e^\pm$.
For either sign write
\begin{equation}\label{eq:layers}
 Y=\min\{Y,a\}+\sum_{g=a,2a,\ldots,1/2}H_g(Y),\qquad H_g(y)=\min\{g,(y-g)_+\}.
\end{equation}
The term $H_g(Y)$ is the length of $[0,Y]\cap[g,2g]$.
For example, with $a=1/8$ and $Y=5/8$, the successive terms, including the first, are $1/8,1/8,1/4,1/8$.
The first term has range only $a$, so we can afford to read it exactly from the full string.
In every other term use an \emph{upper} estimate of $\ell_P(e)$ from the source string at resolution $g$.
Take the decoded price plus $\eps g$, capped at two, or take two if a specified list contains $e$.
The shortfall decreases with price and the surplus increases with price.
This single choice therefore underestimates the shortfall layers and overestimates the surplus layers.
Write $\widehat Y^\pm$ for the resulting sums.

Unless a list containing $e$ is specified, the error in a layer is at most $2\eps g$ and is zero when $Y\le g/2$.
Summing $2\eps g$ over dyadic $g<2Y$ gives at most $8\eps Y$.
On a specified list we use only the range bound $g$ on the error.
The pair still has $aw<1$, so neither of its two possible lists at any resolution has been activated.
Thus the two lists at resolution $g$ each have probability at most $\gamma_j$ under the \emph{old} distribution, since we activated all more likely lists before choosing the probe.
Their total expected error across resolutions is at most $\sum_g2g\gamma_j\le2\eps da$.
We have proved
\begin{equation}\label{eq:oneway}
 \widehat Y^-\le Y^-,\qquad \widehat Y^+\ge Y^+,\qquad \E_\pi[|\widehat Y^\pm-Y^\pm|]\le8\eps B_e^\pm+2\eps da.
\end{equation}
Only the last inequality uses the old distribution.
Under the new distribution we need just the two pointwise inequalities, even if some list probabilities have increased.

Apply \eqref{eq:transfer} term by term to the estimates in \eqref{eq:layers}, dividing each term by its range $g$ and taking $g=a$ for the first term.
Each normalized layer is a function of just one string, so its expectation is taken under the corresponding string distribution.
The ranges sum to $a+\sum_g g=1$.
The additive errors from the cutoffs therefore sum to $O(n^{-10})$.
For the divergence terms we have
\[
 a\cD(\pi',\pi)+\sum_g g\cD(\pi'_j,\pi_j)\le aw\Delta/u,
\]
by \eqref{eq:progress} and $v\le w$, with $j$ restricted to this source.
Indeed, multiplying the coefficient $g/(av)$ by $aw$ gives $gw/v\ge g$.
With $R=O(aw\Delta/u+n^{-10})$, the two directions of \eqref{eq:transfer} and the bounds in \eqref{eq:oneway} give
\[
 \begin{aligned}(1-8\eps)B_e^--2\eps da&\le \E_\pi[\widehat Y^-]\le1.01\,\E_{\pi'}[\widehat Y^-]+R\le1.01\,\widetilde B_e^-+R,\\
\widetilde B_e^+&\le\E_{\pi'}[\widehat Y^+]\le1.01\,\E_\pi[\widehat Y^+]+R\\
&\le1.01\bigl((1+8\eps)B_e^++2\eps da\bigr)+R.\end{aligned}
\]
Substituting $\eps=10^{-6}$ and $n^{-10}=o(da)$ proves \eqref{eq:both}.

For coverage, the new shortfall is zero and $B_e^->da/64$, so \eqref{eq:both} implies $\Delta=\Omega(ud/w)$.
For surplus, $a=2\tau$, $w=t$, and $B_e^+<2\tau$.
By \eqref{eq:progress}, the sum of the two endpoint changes in absolute value is at most $2\sqrt{\tau\Delta/\omega}$.
The old violation is the sum of the new residual $h'_x+h'_y-\widetilde B_e^+$, the two endpoint decreases, and the rise $\widetilde B_e^+-B_e^+$.
The new penalty bounds the first term and \eqref{eq:both} bounds the last, giving
\[
 \frac{\tau}{4}< h_x+h_y-B_e^+ \le \frac{b^8t\Delta}{\omega}+2\sqrt{\frac{\tau\Delta}{\omega}}+0.05\tau+O(\tau t\Delta/u).
\]
Put $X=b^8t\Delta/r$.
After division by $\tau$, using $\omega\tau=r/1024$ and $u=r/b^7$, we get $0.20\le O(X+\sqrt X)$.
Thus $X=\Omega(1)$ and $\Delta=\Omega(r/(b^8t))$.

In particular, every positive probe costs $\Omega(r/(b^{10}w))$.
Also every activation costs exactly $u(bg/a)\gamma_j=\eps ud=\Omega(r/b^{10})$.
The budget $2nr$ bounds both the sum of reciprocal weights on positive probes and the total number of activations by $O(nb^{10})$.

\subsection{Advancing the Remaining Pairs}\label{sec:extract}

The stopping rule identifies the pairs that need a new source.
We now recover a matching weight from the same optimizer that produced the cover.
This lets us apply \lem{lem:encode} without any further probes.

\begin{proof}[Completion of the proof of \lem{lem:local} assuming \lem{lem:encode}]
Consider the still unknown, nondeferred pairs in $\Omega$.
Leave a pair at its old scale if it has an endpoint with $h$-value $\tau$.
It earns the required surplus by \eqref{eq:stop}.
We want to halve the scales of the pairs with both $h$-values below $\tau$.
When $\tau t\ge1$, advance each such pair immediately.
No new source is needed at this scale.
Suppose $\tau t<1$.

\medskip
\noindent\emph{A matching weight from optimality.}
Suppose a vertex has $h_x<\tau$.
The quadratic term alone would favor increasing $h_x$.
The incident penalties must offset this decrease in cost.
Each has slope at most $\omega/(b^8t)$, so their combined effect must come from many edges.
We will take half of each slope as a bonus cap in \lem{lem:dual}.

We need slopes for the positive parts of affine functions in \eqref{eq:objective} and \eqref{eq:reg} for which the current optimizer remains optimal after linearization.
To see that the slopes can be chosen simultaneously, replace each term $\beta(L)_+$ with $L$ affine by $\beta\xi$ subject to $\xi\ge0$ and $\xi\ge L$, using a separate variable for each term.
Linearizing the smooth terms at the optimum gives a linear program with the same point optimal, by the directional derivative condition.
In its dual, the two multipliers associated with $\xi$ sum to $\beta$.
By complementary slackness the multiplier of $\xi\ge L$ is zero for $L<0$ and $\beta$ for $L>0$.
At a tie it gives a valid slope in $[0,\beta]$.
Using these multipliers leaves a linear objective minimized at the same $(\pi,h)$ on the simplex and box.

Let $\chi_e$ denote the chosen slope of the penalty on $e\in E(J)$, including its coefficient, and zero off $J$.
Thus $0\le\chi_e\le\omega/(b^8t)$ and $\chi_{xy}>0$ implies $B_{xy}^+\le h_x+h_y$.
The coefficient of $h_x$ in the linearization is $d_\chi(x)+(\omega/\tau)\mu_x(h_x-6\tau)$.
When $h_x<\tau$ the coefficient must be nonnegative, since increasing $h_x$ is feasible.
When $h_x>0$ the coefficient must be nonpositive.
Hence
\begin{equation}\label{eq:hbound}
 h_x<\tau\ \Longrightarrow\ d_\chi(x)\ge5\omega\mu_x,\qquad h_x>0\ \Longrightarrow\ d_\chi(x)\le6\omega\mu_x.
\end{equation}
For $P\in\cP(H)$ set $S_\chi(P)=\sum_{e\in E(J)}\chi_e(\ell_P(e)-1)$.
All candidates cover $J$, so
\[
 \E_\pi[S_\chi(P)]=\sum_e\chi_eB_e^+\le\sum_xh_xd_\chi(x)\le18n\omega\tau.
\]
The last inequality uses the upper degree bound in \eqref{eq:hbound} only at vertices with $h_x>0$.

We next use the same slopes in the price coordinates.
Since $B_e^+=\E_\pi[\ell_P(e)-1]$ on $J$, the coefficient of $\pi(P)$ is $C(P)-S_\chi(P)+R_P$.
Each point mass is feasible for the linearized problem on the simplex, so its coefficient is at least the average under the minimizing $\pi$.
The average is at least $\nu(H)-18n\omega\tau$ since $R_P\ge0$.
By \eqref{eq:deriv} and $\omega\tau=r/1024$,
\[
 S_\chi(P)\le1.01(C(P)-\nu(H))+18n\omega\tau+nr/100 \le2(C(P)-\nu(H))+nr.
\]

The factor two suggests taking bonus caps $\chi/2$ in \lem{lem:dual}.
On $J$ we have $(2-q_P(e))_+=1-(\ell_P(e)-1)$.
Thus the dual objective in \eqref{eq:bonus} for every grid cover is
\[
 C(P)-S_\chi(P)/2+|\chi|/2\ge\nu(H)+|\chi|/2-nr/2.
\]
The unrestricted dual minimum can be smaller by at most $n^{-9}$.
By equality with the primal maximum $|f|+|z|$ and the identity $|\chi|/2-|z|=|\chi/2-z|$ for $z\le\chi/2$, we obtain
\begin{equation}\label{eq:extracted}
 \nu(H)-|f|+|\chi/2-z|\le nr/2+n^{-9}\le nr,\qquad 0\le z\le f,\quad z\le\chi/2.
\end{equation}
Both terms on the left are nonnegative, since a matching weight has size at most $\nu(H)$.
The first term gives near-optimality of $f$, while $z\le\chi/2$ gives the support and edge bound in \eqref{eq:subweight}.
The second term limits the number of vertices at which $z$ can lose substantial incident weight.

Mark all vertices with $d_z(x)\ge\omega\mu_x$.
Each remaining vertex with $h_x<\tau$ has degree at least $3\omega\mu_x/2$ in $\chi/2-z$ by \eqref{eq:hbound}.
By \eqref{eq:extracted} the sum of all degrees in $\chi/2-z$ is twice its weight, at most $2nr$.
As $\mu_x\ge1$, the number of these vertices is at most $4nr/(3\omega)\le2048n\tau$.
Give them extra marks.

\medskip
\noindent\emph{Updating sources.}
Every endpoint of a pair awaiting advancement now has an ordinary or an extra mark.
The graph $J$ satisfies \eqref{eq:rect} by \lem{lem:filter}, so apply \lem{lem:encode} with $H_{\run}=H$.
Among the pairs awaiting advancement, defer those touching a discarded mark by doubling their weights.
Advance every other such pair to scale $\tau$.
For endpoints in distinct groups use the new record as source.
For endpoints in one group the record gives no price estimate.
Raise the weight to $1/\tau$ as part of the advance, so $a_ew_e=1$ and the pair needs no source.
This increase completes the pair for this batch.
A deferred pair keeps its old scale and can still use its old source if needed, since weights never decrease.
All increases go to larger powers of two at most $2^b$, since $a,\tau\ge r\ge1/n$ and doublings occur only when $\tau t<1$.

\medskip
\noindent\emph{Total weight increase.}
Table~\ref{tab:charges} accounts for all increases in a call.
In the first row an occurrence is one list activation, which can affect many pairs.
In the other rows we count pairs.
Only the first row applies when $\tau t\ge1$.

\begin{table}[htb]
\centering
\caption{Weight increases in one local search.}\label{tab:charges}
\smallskip
\small
\begin{tabular}{@{}llll@{}}
\toprule
Cause & Occurrences & Increase per occurrence & Total increase\\
\midrule
List activation & $O(nb^{10})$ & $O(1/r_s)$ & $O(n^2 b^{10})$\\
Rectangle deferral & $O(n^2b^{10}/t)$ & $t$ & $O(n^2 b^{10})$\\
Same group & $O(n\tau/r)$ & $\le1/\tau$ & $O(n/r)$\\
Discarded mark & $O(|\Omega|/b^2)$ & $t$ & $O(t|\Omega|/b^2)$\\
\bottomrule
\end{tabular}
\end{table}
Each activation raises the weights of at most $O(a/r_s)$ pairs by at most $1/a$ each.
The cancellation of $a$ gives the first row since $1/r_s\le n$.
Each positive surplus probe has weight $t$, so there are $O(nb^{10}t)$ of them.
Thus \lem{lem:filter} gives $O(n^2b^{10}/t)$ doublings, each of cost $t$.
In a new record each mark shares a group with $O(\tau/r)$ others, giving the third row.
Finally, the discarded marks have total $\mu$-weight $O(n/b^2)$, so by \eqref{eq:domain} their doublings cost $O(t|\Omega|/b^2)$.
Since $1/r\le n$, summing the four rows and using the positive-probe bound of Section~\ref{sec:charge} proves \eqref{eq:localcost}.
\end{proof}

\paragraph{Implementing the decision tree.}
The set of candidate covers is finite.
The objective is piecewise quadratic with rational coefficients and the constraints are linear.
One may enumerate their pieces and the active constraints and solve the resulting linear optimality systems over the rationals.
This gives rational minimizers and multipliers, and the matching linear programs admit rational optima.
The records constructed below use only finite searches and rational operations.

\section{Predicting Prices by Short Walks}\label{sec:walk}

Fix the data of \lem{lem:encode}, including the graph $H_{\run}$ and the weights $f,z$.
Recall that $S=1/(rt)$ and $\omega=r/(1024\tau)$.
The inequalities $r\le\tau$ and $\tau t<1$ give $1\le\tau/r<S\le n$.

We want one short sequence of candidate endpoints to serve many starting vertices.
To see the role of $S$, suppose each starting vertex has $S$ equally likely endpoints.
A uniform proposal from $V$ then succeeds with probability $S/n$, so $O(nb/S)$ shared proposals suffice to reach every start with high probability.
This fits the desired description length since $n/S=nrt\le n\tau t$.
Section~\ref{sec:share} constructs a walk whose endpoint probabilities are bounded by $2/S$, and Section~\ref{sec:code} handles the resulting nonuniform distributions.

The walk must also use very little weight inside small, nearly tight odd sets.
An edge inside such a set may have price one entirely since of the set price, revealing little about its endpoint prices.
Section~\ref{sec:code} will quantify the error from these edges.

We turn $z$ into a matrix $Z$ on two copies of $V$, then delete entries to control all small odd sets simultaneously.
Use the ordinary marks on the left and all of $V$ on the right.
Give the incidence between left $x$ and right $y$ weight
\[
 Z_{xy}=\frac{\omega\mu_x}{d_z(x)}\,z_{xy}
\]
when $x$ is an ordinary mark, and set every missing row to zero.
By the definition of ordinary marks the multiplier is at most one.
Thus the row has sum $\omega\mu_x$ and each entry is at most $f_{xy}$.
Write $Z(I,B)=\sum_{x\in I,y\in B}Z_{xy}$.
We will also view $Z$ as a directed weight on $V$, where $Z_{xy}$ and $Z_{yx}$ may differ.
These are two distinct bipartite incidences.

By \eqref{eq:subweight} and \eqref{eq:rect}, for every $I$ and every $B$ with $|B|\le b^4 S$,
\begin{equation}\label{eq:smallrect}
 Z(I,B)\le b^{-3}\omega(|I|+|B|).
\end{equation}
Indeed, $Z$ is supported on $J$ and $Z(I,B)/\omega\le e_J(I,B)/(b^8t)$.
Dividing the right side of \eqref{eq:rect} by $b^8t$, the linear term is at most $4b^{-8}\log(n+1)(|I|+|B|)$.
The product term is at most $4b^{-8}(t/n)|I||B|\le4b^{-4}(s/n)|I|$, and $s\le n$.
The estimate continues to hold as entries are deleted.

\subsection{Deleting Weight Inside Nearly Tight Odd Sets}

The slack of an odd set $Q$ is $c_f(Q)-1$.
We want the internal weight of $Q$ to be at most a constant times this slack.
In particular, a tight set must lose all its internal weight.
The bound \eqref{eq:smallrect} controls each small set separately, but summing it over overlapping sets could count a vertex many times.
The next lemma bounds the total weight we need to delete.

\begin{lemma}[Deletion inside nearly tight odd sets]\label{lem:delete}
Let $f$ denote a matching weight and $Z$ a directed weight with $0\le Z_{xy}\le f_{xy}$.
Suppose $L\ge1$ and $\eta\ge0$ satisfy $Z(P,P)\le\eta |P|$ whenever $|P|\le2L$.
One can delete directed entries of total weight $O(\eta n+n/L)$ to obtain $Z'$ satisfying
\begin{equation}\label{eq:internal}
 Z'(Q,Q)\le100(c_f(Q)-1)\qquad\text{for every odd }Q\text{ with }|Q|\le L.
\end{equation}
\end{lemma}

\begin{proof}
While an odd set violates \eqref{eq:internal}, record it and delete every remaining entry inside it.
Each step deletes positive weight.
Let $D_*$ denote the total weight deleted.
At the time we record $Q$, the weight deleted in that step exceeds $100(c_f(Q)-1)$.
Thus the recorded sets have total slack at most $D_*/100$, even if the sets overlap.
We bound $D_*$ by reorganizing these sets for the analysis.

Initially all vertices are active.
Apply the following operations until neither applies, giving the first operation priority.
Sets keep all their vertices, including inactive ones, when computing intersections and cuts.
\begin{enumerate}
\item If a set contains more than $L$ active vertices, remove the set from the family and deactivate all its active vertices.
\item If two sets have odd intersection, replace them by their union.
\end{enumerate}
Each operation reduces the number of sets.
When $A\cap B$ is odd, $A\cup B$ is odd as well.
Submodularity of the cut and $c_f(A\cap B)\ge1$ give
\[
 c_f(A\cup B)-1\le c_f(A)+c_f(B)-c_f(A\cap B)-1\le(c_f(A)-1)+(c_f(B)-1).
\]
Thus the sum of the slacks of the removed sets and the terminal family is at most $D_*/100$.

When a set $Q$ is removed, its active part $U$ has at most $2L$ vertices.
Only a merge could have caused an excess, and removals have priority.
The weight inside $U$ is at most $\eta |U|$.
Every other active vertex lies outside $Q$, so the two directions between $U$ and the other active vertices together weigh at most $2c_f(Q)$.
These charges cover every deleted entry with an endpoint that becomes inactive, by considering the first deactivation.
The active parts are disjoint, and fewer than $n/L$ removals occur.
Writing $E_1$ for the total slack of the removed sets, the cost so far is at most $\eta n+2n/L+2E_1$.

It remains to count deleted entries between vertices that stay active.
The terminal sets have pairwise even intersections.
An internal pair of a recorded set stays internal to its union after a merge.
Thus the two endpoints of every remaining deleted entry have a common terminal set.
For an active vertex $x$ let $A_x$ be the indices of the terminal sets containing it.

Call a pair $xy$ bad if $|A_x\setminus A_y|\ge2$ or $|A_y\setminus A_x|\ge2$.
Take two witnessing sets $Q_1,Q_2$ containing, say, $x$ but not $y$.
Draw one matching $M$ with edge marginals $f$ as in Section~\ref{sec:dual}.
For any odd $Q$, the value $c_M(Q)$ counts vertices of $Q$ unmatched or matched outside $Q$, and is odd.
Suppose $xy\in M$.
If $c_M(Q_1)=c_M(Q_2)=1$, then $x$ accounts for the unique such vertex in each set.
Every other vertex of the intersection would have to be matched inside both sets and hence inside $(Q_1\cap Q_2)\setminus\{x\}$.
This is impossible since the intersection has even size.
Charge $xy$ to one of the two sets with cut value at least three.
A set receiving a charge receives at most $c_M(Q)$ such charges, since all charged edges cross its cut.
For $c_M(Q)\ge3$ this is at most $3(c_M(Q)-1)/2$.
Let $E_2$ denote the total slack of the terminal sets.
Since $\E[c_M(Q)]=c_f(Q)$, the expected number of charged edges is at most $3E_2/2$.
This expectation is the sum of $f_{xy}$ over the bad pairs under consideration.
The two directed weights on each pair sum to at most $2f_{xy}$, so their total is at most $3E_2$.

For any other pair under consideration the two index sets have a common member and each has at most one private member.
Order the terminal sets uniformly at random and assign each active vertex to its first containing set if one exists.
The endpoints are assigned together exactly when the first index of $A_x\cup A_y$ belongs to the intersection.
This has probability $|A_x\cap A_y|/|A_x\cup A_y|\ge1/3$.
Each resulting group has at most $L$ vertices, and the groups are disjoint.
Their total internal weight is at most $\eta n$, so these pairs have weight at most $3\eta n$.
Combining the three contributions and using $E_1+E_2\le D_*/100$, we obtain
\[
 D_*\le (\eta n+2n/L+2E_1)+3E_2+3\eta n\le 4\eta n+2n/L+3D_*/100.
\]
Moving the last term to the left proves the claim.
\end{proof}

The same proof works if the two size tests count only vertices in a fixed subset $W\subseteq V$.
Count only active members of $W$ in the removal rule, but still deactivate the entire set and compute all cuts on the full vertex set.

\paragraph{Preparing the matrix.}
Call an odd set \emph{small} when $|Q|\le S$.
A loss of $O(n\omega/b^2)$ in row weight will let us discard rows of total $\mu$-weight $O(n/b^2)$.
To keep $n/L$ within this allowance we take $L=b^3S$ in \lem{lem:delete}.
Since $2L\le b^4S$, \eqref{eq:smallrect} supplies the hypothesis of \lem{lem:delete} with $\eta=2\omega/b^3$ directly.
Also $1/S=rt<r/\tau=1024\omega$.
Thus deleting $O(n\omega/b^3)$ weight controls every small odd set at once.

Now repeatedly discard any row of degree below $\omega\mu_x/4$ or column of degree below $\omega/b^2$.
Each discarded row has lost at least $3\omega\mu_x/4$ of its initial weight to the simultaneous deletion and earlier column removals.
All column removals cost at most $n\omega/b^2$.
Consequently the discarded rows have total $\mu$-weight $O(n/b^2)$.
Write $Z$ for the remaining matrix, with row and column sums $d_L,d_R$.
Since further deletions can only decrease the internal sums, on surviving rows and columns we have
\begin{equation}\label{eq:peeled}
 d_L(x)\ge\omega\mu_x/4,\qquad d_R(y)\ge\omega/b^2,\qquad Z(Q,Q)\le100(c_f(Q)-1)\quad(|Q|\le S,\ |Q|\text{ odd}).
\end{equation}

\subsection{Sharing Walk Endpoints}\label{sec:share}

The walk alternates between the row and column copies of $V$.
Its endpoint includes a parity bit so that we can tell on which copy it stopped.
We need two bounds on the distribution.
A bound on the probability of a single endpoint will allow many starts to share the same proposals.
A bound on the total cost of the walks will limit the number of predictions the encoder has to correct.

\begin{lemma}[Short walks with dispersed endpoints]\label{lem:walk}
From each surviving row $x$ one can compute a distribution $K_x$ on endpoints $(v,\delta)\in V\times\{0,1\}$ of alternating walks of length at most $4b$, with $\delta$ the parity of the length.
Every atom has probability at most $2/S$.
For arbitrary nonnegative incidence costs $l_{xy}$, the walks satisfy
\begin{equation}\label{eq:flow}
 \sum_x d_L(x)\E_x\left[\sum_{\text{steps }xy}l_{xy}\right]\le 8b\sum_{x,y}Z_{xy}l_{xy}.
\end{equation}
A traversal in either direction uses the cost of the same bipartite incidence.
\end{lemma}

\begin{proof}
We will stop mass at each vertex until it reaches a prescribed capacity.
Only a small number of vertices can fill their capacities, so the continuing walk will use few columns at each step.
We first show that on any such set of columns the walk contracts rapidly.

Restrict $Z$ to any set of at most $S$ surviving columns.
For subsets $I,B$ of the two sides in this restriction, \eqref{eq:smallrect} and \eqref{eq:peeled} imply
\[
 Z(I,B)\le\eta(d_L(I)+d_R(B)),\qquad \eta=1/64,
\]
for large $b$.
Indeed, $\omega|I|\le4d_L(I)$ and $\omega|B|\le b^2d_R(B)$, where these sums use the full degrees before restricting the columns.
Let $u,v$ satisfy $\sum_x d_L(x)u_x^2=\sum_y d_R(y)v_y^2=1$, with $v$ supported on the chosen columns.
Integrate the rectangle bound for $I_z=\{x:u_x^2\ge z\}$ and $B_z=\{y:v_y^2\ge z\}$.
The incidence $xy$ contributes for an interval of length $\min(u_x^2,v_y^2)$, so
\[
 \sum_{x,y}Z_{xy}\min(u_x^2,v_y^2)=\int_0^\infty Z(I_z,B_z)\,dz\le2\eta.
\]
Replacing the minimum by the maximum gives a sum at most two, since $\max(u_x^2,v_y^2)\le u_x^2+v_y^2$.
The product of the minimum and maximum is $u_x^2v_y^2$.
Cauchy--Schwarz therefore gives
\[
 \sum Z_{xy}|u_xv_y|\le 2\sqrt\eta=1/4.
\]
Equivalently, the normalized matrix $D_L^{-1/2}ZD_R^{-1/2}$ on these columns has operator norm at most $1/4$, where $D_L,D_R$ are the full diagonal degree matrices.

Start one unit of mass at $x$ and move proportionally to incidence weights.
For this start, give each vertex on each side a capacity $1/S$ for stopped mass, shared across all steps.
After every step stop as much arriving mass as the remaining capacity allows, and continue with the excess.
At a given vertex split all arriving paths in the same proportion.
For example, if a vertex has already stopped $3/(4S)$ units and receives $1/(2S)$, it stops $1/(4S)$ more and sends the other $1/(4S)$ on.
Every vertex with continuing mass has filled its capacity, so at most $S$ vertices carry continuing mass.

Measure mass vectors in the norm $\|p\|^2=\sum_z p_z^2/d(z)$, with $d(z)$ the full degree.
In coordinates $p_z/\sqrt{d(z)}$ the transition uses the normalized matrix or its transpose.
On a step to the right we need only the columns with continuing output, and on a step to the left the input already uses at most $S$ columns.
Stopping decreases coordinates, so the continuing norm decreases by a factor of at least four per step.

The initial norm is $1/\sqrt{d_L(x)}\le2/\sqrt\omega$.
By domination by $f$, the total degree on either side is at most $n$.
After $4b$ steps Cauchy--Schwarz bounds the remaining mass by
\[
 \sum_z p_z\le\left(\sum_z d(z)\right)^{1/2}\|p\|\le2\sqrt{n/\omega}\,4^{-4b}<1/2,
\]
where $\omega\ge1/(1024n)$.
Condition on stopping within these steps.
Each copy has stopped at most $1/S$ mass and the side determines the parity, so each endpoint has conditional probability at most $2/S$.

For the cost bound, multiply the unit walk from each $x$, including its stopped mass, by $d_L(x)$.
Without stopping, the mass at each vertex of the current side equals its degree and each incidence carries $Z_{xy}$ per step.
Stopping only reduces this flow, and conditioning increases each start's expected cost by at most a factor of two.
This proves \eqref{eq:flow}.
\end{proof}

\section{Encoding the Odd-Set Prices}\label{sec:code}

We now finish the proof of \lem{lem:encode}.
Fix $f$, the surviving matrix $Z$ of \eqref{eq:peeled}, and the endpoint distributions from \lem{lem:walk}.
An odd set of size at most $S$ is small, and one of size greater than $S$ is large.
Large sets induce a tree metric, so the same walks can predict both a vertex price and a position in that tree.
For small sets we must also determine how much price two vertices share by belonging to the same set.

We first partition the marks using $f$ and $Z$ alone.
The partition lets us identify the pairs for which a shared small set could matter.
We then fix the cover to be encoded and use the walks to describe its vertex prices and large-set prices.
The last part of the encoding supplies the shared small-set prices or specifies a list of exceptions.

\subsection{A Common Partition for All Covers}

Ideally, all marked vertices of a small tight odd set would lie in one group.
Pairs within a group require no price estimate.
For nearly tight sets, we bound the total number of marks outside their assigned groups, weighted by the set prices.
The difficulty is to choose the groups before knowing which odd sets have positive price.
To favor sets that collect many rows with weight going outside, minimize the following modified cut on odd sets.
\[
 F(U)=c_f(U)-\tfrac12 Z(U,\overline U).
\]
Here $Z$ has zero weight on incidences with $\bot$.
Since $Z(U,\overline U)\le c_f(U)$, the factor $1/2$ keeps the score at least half the original cut.
A low score can therefore accommodate only a few rows sending substantial weight outside, as needed for the group size bound.

While a surviving row remains, choose an odd set $U$ of at most $2S$ remaining vertices minimizing $F(U)$.
Remove its vertices from consideration, always evaluating $F$ on the original graph and the fixed matrix of \eqref{eq:peeled}.
The surviving rows in $U$ sending at least $\omega\mu_x/8$ outside $U$ form a group.
Discard the ordinary marks of the other rows in $U$.
Each extra mark forms its own singleton group and will be represented explicitly.

A singleton with a surviving row has score below one, since its cut has value one and its row is nonzero.
Since $F(U)\ge c_f(U)/2$, we have $c_f(U)<2$.
Each row kept in the group sends at least $\omega/8$ outside, and their combined outgoing weight is at most $c_f(U)$.
Thus the group has at most $16/\omega=O(\tau/r)$ vertices.
An empty group can be ignored in the partition.
Each discarded row sends at least $\omega\mu_x/8$ inside $U$ by \eqref{eq:peeled}.
Since the chosen sets are disjoint and have size at most $2S$, the additional discarded $\mu$-weight is at most
\[
 \frac8\omega\sum_U Z(U,U)\le\frac{16}{b^3}\sum_U |U|\le\frac{16n}{b^3}
\]
by \eqref{eq:smallrect}.
The walks still use the whole matrix, including these rows.

We call an ordinary group \emph{large} if its defining set $U$ has more than $S$ vertices and \emph{small} otherwise.
This classification depends on $|U|$, even if very few of its vertices remain marked.
At most $n/S$ chosen sets are large.
In the next lemma we count only retained ordinary marks, writing $m(X)$ for their number in $X$.
An empty group retains the size designation of its defining set.
We will use the first bound below to store some marks explicitly and the second to count lists.
Only the first can afford a term proportional to $n/S$, since $n/S=nrt$ depends on $t$.

\begin{lemma}[A common partition for small odd sets]\label{lem:group}
Every small odd set $Q$ has a principal group, possibly empty, chosen independently of the prices.
Let $m_Q$ count the retained ordinary marks of $Q$ outside its principal group.
If $\lambda_Q\ge0$ on small odd sets, $\sum_{Q\ni x}\lambda_Q\le2$ for every $x$, and $\sum_Q\lambda_Q(c_f(Q)-1)\le E$, then
\begin{equation}\label{eq:principal}
 \sum_Q\lambda_Qm_Q=O((E+n/S)/\omega),\qquad \sum_{Q\text{ with small principal group}}\lambda_Qm_Q=O(E/\omega).
\end{equation}
\end{lemma}

\begin{proof}
For each small odd set $Q$ we follow what remains of it as the chosen sets are removed.
The first odd intersection determines the principal group.
Until that point we will bound the number of marks removed by the decrease in the cut, allowing deductions for incidences internal to $Q$.

In this proof alone, $P$ denotes the part of $Q$ still under consideration.
Start with $P=Q$ and process the sets $U$ in removal order.
Write $I=P\cap U$, $J'=P\setminus U$, $K=U\setminus P$, and $O=\overline{P\cup U}$, with $\bot\in O$.
At entry to each step $P$ is odd and consists of remaining vertices.
Write $c=c_f$.
Figure~\ref{fig:cuts} shows which edges occur twice when we compare cuts of these regions.

\begin{figure}[htb]
\centering
\begin{tikzpicture}[x=1cm,y=1cm,font=\small,text=setink,baseline]
\foreach \off/\mode in {0/0,7.1/1}{
\begin{scope}[shift={(\off,0)}]
\draw[setink!45,rounded corners=3pt] (0,0) rectangle (6.25,3.18);
\fill[setblue!10,rounded corners=6pt] (.35,.31) rectangle (4.04,2.05);
\fill[setgreen!10,rounded corners=6pt] (2.21,.31) rectangle (5.90,2.05);
\fill[setink!10,rounded corners=6pt] (2.21,.31) rectangle (4.04,2.05);
\draw[setblue,thick,rounded corners=6pt] (.35,.31) rectangle (4.04,2.05);
\draw[setgreen,thick,densely dashed,rounded corners=6pt] (2.21,.31) rectangle (5.90,2.05);
\node[text=setblue] at (.68,1.76) {$P$};
\node[text=setgreen] at (5.56,1.76) {$U$};
\node at (1.28,.81) {$J'$};
\node at (3.125,.81) {$I$};
\node at (4.97,.81) {$K$};
\node at (5.50,2.69) {$\bot$};
\ifnum\mode=0
\draw[setrust,very thick] (3.125,1.25) -- (3.125,2.69);
\fill[setrust] (3.125,1.25) circle (2pt) (3.125,2.69) circle (2pt);
\node at (2.76,2.69) {$O$};
\node[anchor=west,text=setrust] at (3.21,2.41) {$w_f(I,O)$};
\node at (3.125,-.40) {(a) Even $|I|$, compare $U$ with $K$};
\else
\draw[setrust,very thick] (1.28,1.25)--(4.97,1.25);
\fill[setrust] (1.28,1.25) circle (2pt) (4.97,1.25) circle (2pt);
\node[text=setrust] at (3.125,1.62) {$w_f(K,J')$};
\node at (2.76,2.69) {$O$};
\node at (3.125,-.40) {(b) Odd $|I|$ and $|U|\le S$, compare with $P\cup U$};
\fi
\end{scope}
}
\end{tikzpicture}
\caption{The crossing terms in the two cut identities.}\label{fig:cuts}
\end{figure}
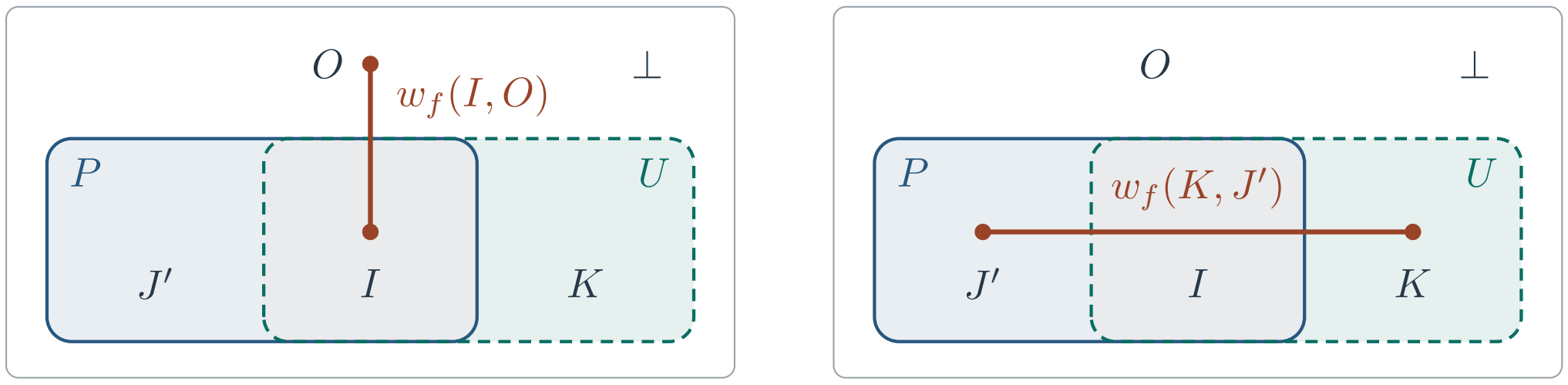

If $|I|$ is even, $J'$ and $K$ are both odd.
In particular, $K$ was available when $U$ was chosen.
In Figure~\ref{fig:cuts}(a), expanding $c(P)+c(U)-c(J')-c(K)$ cancels every edge except those between $I$ and $O$, each counted twice.
Using $F(K)\ge F(U)$ gives
\begin{equation}\label{eq:even}
 \begin{aligned} c(P)-c(J')&=2w_f(I,O)+c(K)-c(U)\\
&\ge 2Z(I,O)-\tfrac12 Z(I,\overline U)\\
&\ge (\omega/8)m(I)-2Z(I,J'). \end{aligned}
\end{equation}
For the second line, rows of $K$ keep all the incidences they sent outside $U$, so
\[
 c(K)-c(U)\ge\tfrac12\bigl(Z(K,\overline K)-Z(U,\overline U)\bigr)\ge-\tfrac12 Z(I,\overline U).
\]
Also $Z(I,O)=Z(I,\overline U)-Z(I,J')$ and each retained row in $I$ sends at least $\omega/8$ outside $U$.
This proves the last line.
Replace $P$ by $J'$ and continue.

At the first odd intersection, choose the group of $U$ as principal and stop.
The remaining marks to count are in $J'$.
Now $I$ and $P\cup U$ are odd.
If $|U|\le S$, then $|P\cup U|\le2S$ and the union was an available choice.
In Figure~\ref{fig:cuts}(b), $c(P)+c(U)-c(I)-c(P\cup U)=2w_f(K,J')$.
Using $c(I)\ge1$ and $F(P\cup U)\ge F(U)$ gives
\begin{equation}\label{eq:oddsmall}
 \begin{aligned} c(P)-1&\ge c(P\cup U)-c(U)+2w_f(K,J')\\
&\ge\tfrac12\bigl(Z(J',O)-Z(U,J')\bigr)+2w_f(K,J')\\
&\ge(\omega/8)m(J')-Z(P,P). \end{aligned}
\end{equation}
In the second line, passing from $U$ to $P\cup U$ adds the outgoing incidences from $J'$ to $O$ and removes those from $U$ to $J'$.
For the last line expand $Z(J',O)=d_L(J')-Z(J',P)-Z(J',K)$ and $Z(U,J')=Z(I,J')+Z(K,J')$.
The two directions between $K$ and $J'$ together weigh at most $2w_f(K,J')$.
The other deductions are internal to $P$, and $d_L(J')\ge(\omega/4)m(J')$.

If $|U|>S$, the union may exceed the size limit.
We use $c(P)=c(I)+c(J')-2w_f(I,J')$ to get
\[
 c(P)-1\ge c(J')-2w_f(I,J')\ge(\omega/4)m(J')-Z(P,P)-2w_f(I,J'),
\]
since $c(J')$ dominates the outgoing weight of $J'$.
If there is no odd intersection, take a small empty principal group. Empty groups are placeholders for this count and require no lists.
The last $P$ then has no retained marks and $c(P)\ge1$.

The sets $I$ removed in \eqref{eq:even} are pairwise disjoint and avoid the final $P$.
Thus no term $Z(I,J')$ overlaps a later such term or the deduction $Z(P,P)$ in \eqref{eq:oddsmall} and the large-set case.
All internal deductions together are at most $2Z(Q,Q)$.
Writing $A_Q=2w_f(I,J')$ only in the large case and zero otherwise, telescoping gives
\[
 (\omega/8)m_Q\le c_f(Q)-1+2Z(Q,Q)+A_Q\le201(c_f(Q)-1)+A_Q.
\]
For a fixed large $U$, every edge charged in $A_Q$ crosses $U$ and has both endpoints in $Q$.
For each such edge $xy$, the sum of $\lambda_Q$ over the sets charging it is at most $\sum_{Q\ni x}\lambda_Q\le2$.
Including the factor two in $A_Q$, the contribution of this $U$ is at most $4c_f(U)<8$.
Summing over at most $n/S$ such sets proves the first bound.
Restricting the sum to sets with a small principal group removes every $A_Q$ term and gives the second bound.
\end{proof}

\subsection{Recovering Vertex Prices and Tree Distances}

Fix a candidate $P=(p,\lambda)$, a resolution $g$, and $D$ as in \eqref{eq:eligible}.
By \eqref{eq:subweight}, $C(P)-|f|\le Dnr$.
The record has already fixed the partition and the walk distributions.
The string may now depend on $P$ and $g$.
We start with the vertex prices and the prices of large odd sets.

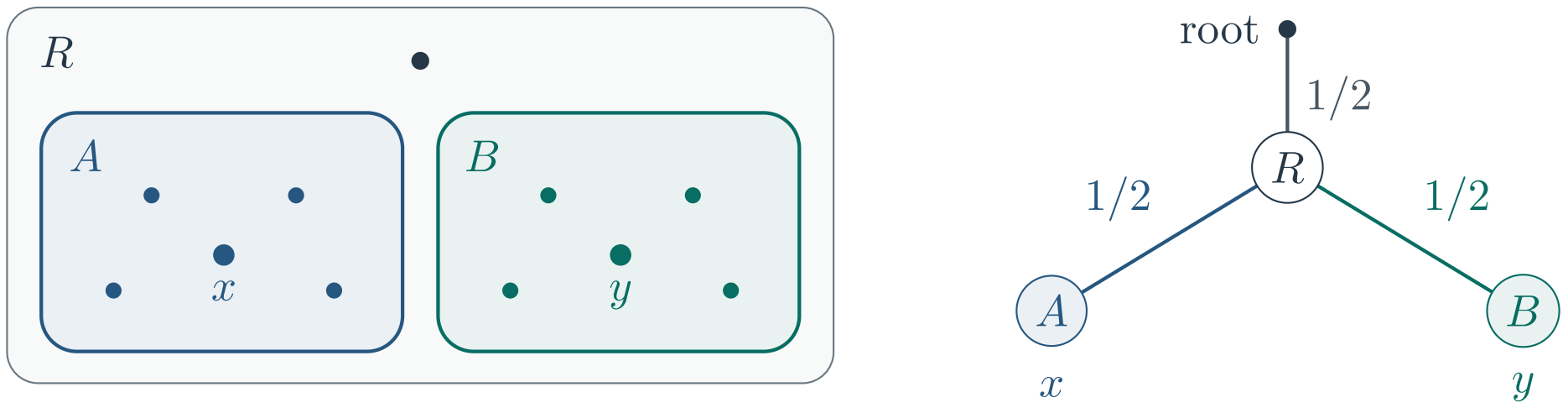
\begin{figure}[htb]
\centering
\begin{tikzpicture}[x=1cm,y=1cm,font=\small,text=setink]
\draw[fill=setink!3,draw=setink!68,rounded corners=7pt] (0,.18) rectangle (6.52,3.14);
\node[anchor=west] at (.12,2.79) {$R$};
\draw[fill=setblue!9,draw=setblue,thick,rounded corners=8pt] (.27,.43) rectangle (3.12,2.31);
\draw[fill=setgreen!9,draw=setgreen,thick,rounded corners=8pt] (3.40,.43) rectangle (6.25,2.31);
\node[text=setblue] at (.62,1.97) {$A$};
\node[text=setgreen] at (3.75,1.97) {$B$};
\fill[setink] (3.26,2.72) circle (2pt);
\foreach \off/\col/\markname in {0/setblue/x,3.13/setgreen/y}{
\begin{scope}[shift={(\off,0)}]
\fill[\col] (.84,.91) circle (1.8pt) (2.58,.91) circle (1.8pt) (1.14,1.66) circle (1.8pt) (2.28,1.66) circle (1.8pt);
\fill[\col] (1.71,1.19) circle (2.4pt);
\node[text=\col,below] at (1.71,1.12) {$\markname$};
\end{scope}
}
\begin{scope}[shift={(10.10,0)}]
\draw[setink!85,thick] (0,2.97)--(0,1.88) node[midway,right] {$1/2$};
\draw[setblue,thick] (0,1.88)--(-1.86,.75) node[midway,above left] {$1/2$};
\draw[setgreen,thick] (0,1.88)--(1.86,.75) node[midway,above right] {$1/2$};
\node[draw=setink,fill=white,circle,inner sep=2pt] at (0,1.88) {$R$};
\node[draw=setblue,fill=setblue!9,circle,inner sep=2pt,text=setblue] at (-1.86,.75) {$A$};
\node[draw=setgreen,fill=setgreen!9,circle,inner sep=2pt,text=setgreen] at (1.86,.75) {$B$};
\fill[setink] (0,2.97) circle (2pt);
\node[anchor=east] at (-.08,2.97) {root};
\node[text=setblue] at (-1.86,.15) {$x$};
\node[text=setgreen] at (1.86,.15) {$y$};
\end{scope}
\end{tikzpicture}
\caption{Three large odd sets and their inclusion tree for $S=4$.}\label{fig:tree}
\end{figure}

Place the large sets of positive price in their inclusion tree, adjoining a root with price zero above all maximal sets.
An edge to a child has length equal to the child's price.
Place a vertex at the lowest node containing it, or at the root if there is none.
Define
\[
 y_x=p_x+\frac12\sum_{\substack{Q\text{ large}\\
x\in Q}}\lambda_Q,\qquad D_0(x,y)=\sum_{Q\text{ large}}\lambda_Q\bigl|\one_{x\in Q}-\one_{y\in Q}\bigr|.
\]
A tree edge separates the positions of $x$ and $y$ exactly when its child set contains just one of them.
Thus $D_0(x,y)$ is their tree distance.
Each large set containing both vertices contributes its full price to $y_x+y_y$.
Each large set containing just one contributes half its price, canceled by $D_0(x,y)/2$.
We obtain
\begin{equation}\label{eq:tree}
 q_P(xy)=y_x+y_y-\tfrac12D_0(x,y)+\sum_{\substack{Q\text{ small}\\
x,y\in Q}}\lambda_Q.
\end{equation}
Write $\Lambda(xy)$ for the last term.
In Figure~\ref{fig:tree}, the sets $A$ and $B$ each have five vertices and their parent $R$ has eleven.
All three prices are $1/2$.
The large sets contribute $1/2$ to each of $y_x$ and $y_y$, and $D_0(x,y)=1$.
After subtracting half the distance, only the price $1/2$ of the common ancestor $R$ remains.

\paragraph{Error along a walk.}
A walk across $xy$ predicts $y_x$ from $1-y_y$ and the tree position of $x$ from that of $y$.
For $Z_{xy}>0$, set
\[
 l_{xy}=q_P(xy)-1+D_0(x,y)+\Lambda(xy).
\]
Set $l_{xy}=0$ elsewhere. On the support of $Z$ this cost
dominates both $|y_x+y_y-1|$ and $D_0(x,y)$.

Indeed, $q_P(xy)\ge1$ on the support of $Z$, and \eqref{eq:tree} gives $y_x+y_y-1=q_P(xy)-1+D_0(x,y)/2-\Lambda(xy)$.

We claim that $\sum_{x,y} Z_{xy}l_{xy}=O(Dnr+n/S)$.
Since $Z_{xy}\le f_{xy}$ in each direction, \eqref{eq:slack} bounds the contribution of $q_P-1$ by $2Dnr$.
For the tree distances,
\[
 \sum_{e\in E(H_{\run})} f_eD_0(e) \le\sum_{Q\text{ large}}\lambda_Qc_f(Q)\le 2Dnr+2n/S.
\]
The first inequality follows by exchanging the edge and set sums, since edges separated by $Q$ have total $f$-weight at most $c_f(Q)$.
For the second, split $c_f(Q)$ into $c_f(Q)-1$ and one.
The slack terms contribute at most $2Dnr$ by \eqref{eq:slack}.
The remaining terms contribute at most $2n/S$ since $\sum_Q|Q|\lambda_Q=\sum_x\sum_{Q\ni x}\lambda_Q\le2n$.
Each edge occurs in at most two orientations in $Z$.
Finally $\sum Z_{xy}\Lambda(xy)=\sum_{Q\text{ small}}\lambda_Q Z(Q,Q)\le200Dnr$ by \eqref{eq:peeled} and \eqref{eq:slack}.

\paragraph{One endpoint per start.}
Put $\kappa=\eps g/8$.
Suppose a walk from $x$ stops at $(v,\delta)$.
Predict the position of $x$ by the position of $v$, and its value $y_x$ by $y_v$ for even parity or $1-y_v$ for odd parity.
The map $y\mapsto1-y$ preserves absolute errors and is its own inverse.
Thus successive substitution bounds the value error by the sum of the incidence costs along the walk.
The triangle inequality gives the same bound for the position error.
The errors depend only on the start and endpoint, including parity.
If either error exceeds $\kappa$, the walk has cost greater than $\kappa$.
Since $d_L(x)\ge\omega/4$, Markov's inequality and \eqref{eq:flow} bound the expected number of such starts by
\begin{equation}\label{eq:bad}
 \frac{32b}{\omega\kappa}\sum_{x,y}Z_{xy}l_{xy} =O(bDn\tau t/g),
\end{equation}
using $1/S=rt$ and $\omega=r/(1024\tau)$.
Linearity of expectation needs only the marginal endpoint law $K_x$ at each start.
This freedom to correlate the choices lets us encode all of them together.

\paragraph{Sharing proposals.}
Storing a separate endpoint for each start could require $\Theta(n\log n)$ bits.
Instead we offer the same sequence of proposals to all starts.
In each trial, draw an endpoint $z=(v,\delta)$ uniformly from the $2n$ possibilities and a threshold uniformly from $[0,2/S]$, independently.
Each start $x$ takes the first proposal whose threshold is at most its endpoint probability $K_x(z)$ from \lem{lem:walk}.
Conditional on still waiting, a fixed start accepts a particular $z$ in the next trial with probability
\[
 \frac{1}{2n}\,\frac{K_x(z)}{2/S}=\frac{S}{4n}K_x(z),
\]
since $K_x(z)\le2/S$.
Thus each trial succeeds with probability $S/(4n)$, and conditional on success the accepted endpoint has law $K_x$.
After $\lceil16nb/S\rceil$ independent trials the expected number of starts still waiting is at most $n\exp(-4b)<1$.

Conditional on acceptance by the last trial, the endpoint still has law $K_x$.
By \eqref{eq:bad}, the expected number of inaccurate predictions plus missed starts is therefore $O(bDn\tau t/g)$.
Some sequence needs at most that many corrections.

To make this choice deterministic, observe that the decoder can compute all $K_x$ from $Z$.
For a proposed $z$, the number of values $K_x(z)$ strictly below the threshold determines all rejections, even in the presence of ties.
It takes $O(b)$ bits to record $z$ and this rank.
Knowing $P$, the encoder can enumerate sequences of endpoints and attainable ranks and choose one minimizing the number of corrections.

Record the sequence and the starts needing correction.
For proposed vertices, corrected starts, and extra marks, store the exact $y$ values and tree positions.
In the subtree joining these positions to the root, retain the root, the positions, and all branching nodes.
Storing their depths and the tree topology preserves distances, since every lowest common ancestor is retained.
There are at most as many branching nodes as recorded positions, and each depth or value takes $O(b)$ bits by the grid condition.

The decoder now knows each mark's value and position to within $\kappa$.
For a pair, the two values contribute at most $2\kappa$ in error and the distance contributes at most $2\kappa$ before multiplication by $1/2$.
The first three terms of \eqref{eq:tree} thus have total error at most $3\kappa$.

\subsection{The Common Small-Set Price}\label{sec:lists}

For pairs of distinguished marks, we will store $\Lambda(xy)$ exactly.
For other pairs between groups, zero will suffice outside a few specified lists.
The two bounds in \eqref{eq:principal} control the number of distinguished marks and the number of lists, respectively.

\begin{proof}[Completion of the proof of \lem{lem:encode}]
For a retained ordinary mark $x$, a small odd set containing $x$ is a \emph{deviation} at $x$ if its principal group differs from the group of $x$.
Use \lem{lem:group} with the small-set prices and $E=2Dnr$, as allowed by \eqref{eq:slack}.
Distinguish all extra marks, all retained marks in large groups, and all retained marks whose deviations have total price at least $\kappa/2$.
There are at most $2048n\tau$ extra marks and at most $16n/(S\omega)$ marks in large groups.
The sum of deviation prices over ordinary marks equals $\sum_Q\lambda_Qm_Q$ by double counting.
Dividing the first bound in \eqref{eq:principal} by $\kappa/2$ therefore bounds the remaining count.
In total there are
\[
 O\left(n\tau+\frac{n}{S\omega}+\frac{Dnr+n/S}{\omega\kappa}\right)=O(Dn\tau t/g)
\]
distinguished marks.
Store the tree of positive-price small sets on these marks using the same compression.
For two distinguished marks $x,y$, the common ancestors are exactly the small sets of positive price containing both, together with the root.
Thus their lowest common ancestor has depth $\Lambda(xy)$.

For each mark $x$, specify the list to a small ordinary group $C$ other than its own if
\[
 \sum_{\substack{Q\text{ small},\ x\in Q\\
\text{principal group of }Q=C}}\lambda_Q\ge\kappa/2.
\]
For ordinary $x$, each term is a deviation with small principal group and occurs in just one list test at $x$.
The second bound in \eqref{eq:principal} thus gives $O(Dnr/(\omega\kappa))$ lists.
Each extra mark lies in sets of total price at most two, so it specifies at most $4/\kappa$ lists.
The total is $O(Dn\tau/g)$, independent of $t$.

Consider a pair $xy$ in distinct groups outside these lists, and suppose $y$ is not distinguished.
Its group $C$ is small and ordinary.
Common small sets with principal group $C$ have total price below $\kappa/2$, since the list from $x$ to $C$ is absent.
All other common small sets are deviations at $y$ and also have total price below $\kappa/2$.
Thus the decoder may use zero for $\Lambda(xy)$ whenever the small-set tree does not give it exactly.
The total error is at most $4\kappa<\eps g$, and clipping to $[0,2]$ preserves this guarantee.

The corrections, distinguished vertices, and list identifiers number $O(bDn\tau t/g)$ in total.
The $O(nb/S)$ proposals fit the same bound since $1/S=rt$ and $r\le\tau$.
Each item, including the tree data per stored node, takes $O(b)$ bits.
Relative to the fixed record, the string encoding $P$ at resolution
$g$ therefore has length $O(b^2Dn\tau t/g)$, as required by
Definition~\ref{def:record}.
We fixed the partition before choosing $P$ and discarded only $O(n/b^2)$ in $\mu$-weight.
This proves \lem{lem:encode}.
\end{proof}

The encoding has two different costs.
Increasing $t$ allows a proportionally longer string, but the number of exceptional lists remains $O(Dn\tau/g)$.
To see why the distinction matters, consider a later search that activates one of these lists.
It may have to raise the weights of $O(\tau/r)$ pairs to $1/\tau$, at a total cost of $O(1/r)$, where $r$ is the precision of the original record.
The bound on lists keeps this part of the accounting in Table~\ref{tab:charges} independent of the original weight $t$.

\section{Query Bound and Discussion}\label{sec:discussion}

\begin{theorem}\label{thm:tree}
A bounded-error quantum simulation of \alg{alg:global} finds a maximum matching in an $n$-vertex graph using $O(n^{3/2}\log^{13} n)$ adjacency-matrix queries in the worst case.
\end{theorem}

\begin{proof}
Sections~\ref{sec:search}--\ref{sec:code} establish \lem{lem:local}.
The induction in \secname{sec:combine} then gives $\nu(G)-\nu(H)<1$ after the last batch.
Hence $\nu(H)=\nu(G)$, so the matching returned by the tree is maximum in $G$.
Each weight is fixed before the answer is known.
Using the path bounds from \secname{sec:combine} in \lem{lem:guess} gives a query bound of
\[
 O\left(\sqrt{(n^2 b^{13})(n b^{13})}\right)
 = O\left(n^{3/2}\log^{13} n\right).\qedhere
\]
\end{proof}

\begin{samepage}
The upper bound of \thm{thm:tree} and the $\Omega(n^{3/2})$ lower bound of \secname{sec:pre} agree up to polylogarithmic factors.
Of the thirteen powers of $\log n$, ten come from the local estimate \eqref{eq:localcost} and three from the number of searches.
To close the gap using \lem{lem:guess}, it would suffice to bound the product of the two worst-case path costs by $O(n^3)$.

Can the same query exponent be achieved in polynomial time?
The tree maintains a potential for every rectangle and optimizes over distributions on covers.
A step towards a polynomial-time algorithm would be to represent these objects compactly while preserving the probe tests and weight updates.
\end{samepage}

\paragraph{Use of generative tools.}
The authors used OpenAI Codex to help design the algorithm, develop and check proofs, review the literature, and draft and revise the manuscript.

\begingroup
\small
\bibliographystyle{alpha}
\bibliography{references}
\endgroup
\end{document}